\documentclass{article}
\PassOptionsToPackage{sort&compress}{natbib}
\usepackage[preprint]{neurips_2026}
\setcitestyle{numbers,square,citesep={,}}  %
\usepackage{parskip}
\usepackage{microtype}
\usepackage[T1]{fontenc}
\usepackage{amsmath,amssymb}
\usepackage{algorithm}
\usepackage{algpseudocode}
\usepackage{graphicx}
\usepackage{adjustbox}
\usepackage{booktabs}
\usepackage{placeins}
\usepackage{url}
\usepackage[hidelinks]{hyperref}
\usepackage{xcolor}
\usepackage{tikz}
\usetikzlibrary{arrows.meta,positioning,fit,backgrounds,calc}
\usepackage[disable,colorinlistoftodos,textsize=scriptsize]{todonotes}
\makeatletter\@ifclassloaded{IEEEtran}{\setlength{\marginparwidth}{1.3cm}}{\setlength{\marginparwidth}{2.2cm}}\makeatother
\makeatletter\newcommand{\fitwidth}[1]{\@ifclassloaded{IEEEtran}{#1}{\begin{adjustbox}{max width=\linewidth}#1\end{adjustbox}}}\makeatother

\providecommand{\appendices}{\appendix}
\let\origparagraph\paragraph
\renewcommand{\paragraph}[1]{\origparagraph{\textbf{#1}}}

\hypersetup{colorlinks=true,linkcolor=blue!70!black,citecolor=blue!70!black,urlcolor=black}

\title{Careful with your Decisions: Attacking LLMs with Shared-backbone Decision Models}
\author{%
  \bf Yusuf Hussein$^{1}$ \quad Kobe Sauwens$^{2}$ \quad Tim Van hamme$^{1}$ \quad Lieven Desmet$^{2}$ \\
  \rule{0pt}{1.5em} $^{1}$Blue41 \quad $^{2}$KU Leuven
}

\begin{document}
\maketitle

\begin{abstract}
  Model providers expose large language models (LLMs) as black boxes, through APIs that return little more than the model's output. This makes attacks such as jailbreaking, prompt injection, and model distillation more difficult and expensive. We show that decision models (DMs) that share a backbone with a provider's LLM are effective surrogates for these attacks. A DM responds to natural language questions by deciding between a user-defined set of options and providing a confidence score alongside its decision at a lower cost per query than LLMs.

We present a newly emerging attack vector in which a black-box attacker is able to use a DM that shares a backbone with a target LLM as a surrogate model for attacking the target. Our results show that by integrating a decision model into existing attack methods, an attacker is able to significantly reduce the number of queries to the target LLM and the overall cost of finding successful attacks across jailbreaking, prompt injection, and model distillation. We further show that exposing shared-backbone DMs leaks a signal similar to that of an LLM's token probabilities. We demonstrate the risks associated with deploying shared-backbone decision models using the OpenAI and Gemini Decisions APIs and show it is feasible to conduct jailbreaking, prompt injection, and model distillation attacks on proprietary production LLMs.

\end{abstract}

\section{Introduction}
\label{sec:introduction}

Large language models (LLMs) have seen widespread deployment as agents where they are exposed to untrusted inputs, such as emails, web pages, and retrieved documents, and can take consequential actions on the user's behalf by executing code, sending messages, or making purchases~\cite{ferragLLMReasoningAutonomous2026,chowa2026agents}. This makes them vulnerable to prompt injection attacks, where an adversary manipulates the content sent to the model in order to hijack its intended task~\cite{liuPromptInjectionAttack2025,greshakeNotWhatYouve2023}. Moreover, the growing capabilities of LLMs in cybersecurity~\cite{folkertsMeasuringAIAgents2026,sperisenAIAgentsPut2026} and biology~\cite{aisi2025frontier} introduce dual-use risks, exposing models to jailbreaking attacks in which an adversary crafts an input that bypasses the LLM's safeguards to elicit harmful outputs~\cite{aisi2025frontier,andriushchenkoAgentHarmBenchmarkMeasuring2025}. We refer to both jailbreaking and prompt injection as adversarial prompt attacks: inputs that cause models to violate their intended behavior. Alongside adversarial prompt attacks, the broad capabilities of frontier LLMs and an increasingly competitive landscape have heightened the risk of knowledge distillation attacks~\cite{hinton2015distilling,xu2024kdsurvey}. Providers must expose their models through public APIs while keeping their training data and pipelines proprietary, which allows adversaries to systematically query these APIs to replicate a model's behavior. Knowledge distillation is the methodology that aims to transfer capabilities from a large \textit{teacher} model to an often smaller student model. When such knowledge distillation occurs without permission from the developer of the teacher it is often referred to as ``stealing''.

To mitigate these risks, models are often deployed with safeguards including safety alignment training~\cite{chenSecAlignDefendingPrompt2025,chenStruQDefendingPrompt2025,daiSafeRLHFSafe2024}, classifiers on their inputs and outputs~\cite{cunninghamConstitutionalClassifiersEfficient2026,shiPromptArmorSimpleEffective2025,liuDataSentinelGameTheoreticDetection2025,chennabasappaLlamaFirewallOpenSource2025}, behavioral monitoring~\cite{wangProbGuardProactiveRuntime2026,abdelnabi2025drift}, architectural defenses~\cite{linSafeHarnessLifecycleIntegratedSecurity2026,debenedetti2026camel,costa2026fides}, and omission of model reasoning and token probabilities~\cite{openai2026distillation,anthropic2026distillationdefenses}. However, these safeguards still fail, with adversarial prompt attacks remaining a major concern for the widespread adoption of LLM applications, as indicated by the OWASP Top 10 for LLM Applications where prompt injections are the highest ranking vulnerability for 2 years in a row~\cite{owasp2025llmtop10,owasp2026llmtop10}.

Similarly, model distillation remains a major concern for frontier LLM providers~\cite{anthropic2026distillation,anthropic2026distillationdefenses,openai2026distillation}, with vendors like OpenAI~\cite{openai2026govmemo} and Anthropic~\cite{anthropic2026distillation} actively defending against model stealing. An obvious defense is providing the attacker with less information. Previously, proprietary model vendors provided access to logprobs, logits and chain of thought tokens through their API, facilitating cheap attacks~\cite{carlini2024stealing}. This has ceased and transformed into only providing the model's text output and truncating token probabilities when available. Other works have shown that not only can the output be restricted to defend against distillation, it can also be perturbed or sampled in a way that decreases the attacker's capability while maintaining output utility~\cite{savaniAntidistillationSampling2025,liDOGeDefensiveOutput2025}.

Existing methods for creating and optimizing adversarial prompts are often costly, with many of them relying on attacker LLMs to generate or refine attack candidates~\cite{chao2025pair,mehrotra2024tap} or requiring many queries to the target~\cite{hughes2025bestofn}, making them slow and expensive. Additionally, attacks often assume stronger adversary capabilities than those present in real deployments~\cite{randoPositionAdversarialML2026}, such as white-box weight access~\cite{zou2023gcg,ferrandTargetingAlignmentExtracting2026}, response pre-filling and token probabilities~\cite{andriushchenkoJailbreakingLeadingSafetyAligned2024}. This is also the case for distillation attacks, which rely on a large amount of target queries and soft labels through token probabilities \cite{xu2024kdsurvey,carlini2024stealing}.

Previous works have established that attack prompts optimized for one LLM can often be transferred to others, with more closely related LLMs exhibiting stronger attack transfer~\cite{angell2025jailbreak}. As such, it is attractive to use surrogate models to find attacks at a lower cost, higher speed, and with fewer queries to the target~\cite{DistillabilityLLMSecurity,ferrandTargetingAlignmentExtracting2026}. An effective attack transfer surrogate must be cheap to query and agree with the target, but existing approaches achieve only one at a time: related LLMs of the same family transfer attacks well at a cost and speed similar to the target~\cite{mehrotra2024tap,chao2025pair}, while small proxies reduce cost per query at the expense of target agreement and often require additional training~\cite{DistillabilityLLMSecurity}. Other works construct a surrogate from white box access, making them ineffective in black-box settings~\cite{ferrandTargetingAlignmentExtracting2026}, or use an unrelated open weight model as a surrogate, which lacks the agreement a shared backbone provides~\cite{sitawarin2024pal}.

Recent ``System One'' decision models (DMs)~\cite{palmer2026kev,almeida2026jev,cloudflare2026clef,openai2026decisions,google2026geminidecisions,torchcast2026decision}, which often share a backbone with existing LLMs and are cheaper per query, satisfy both requirements. In contrast with traditional autoregressive LLMs, which predict the next token, DMs select a choice from a user-defined set of options and provide a confidence score alongside their decision. These models produce their decisions in a single forward pass and do not generate reasoning or formatting tokens, achieving similar performance to LLMs on many tasks at a significantly higher speed and lower cost~\cite{raoDecisionModelsVs2026,duanGeneralDecisionModels2026}.

Therefore, shared-backbone DMs expose an attack vector where an adversary can utilize a surrogate DM to attack a related LLM more effectively. An adversarial prompt attacker is able to optimize their attacks against the DM and transfer attacks directly to the shared-backbone LLM. This is similarly the case for a distillation attacker, who can reduce the cost of distillation labels through querying the DM. Additionally, the DM's confidence score can be integrated into the attack, creating a stronger adversary than one with only black-box LLM access. This is particularly relevant in attacks which depend on soft labels previously only accessible through an LLM's token probabilities, which model providers increasingly restrict access to~\cite{openai2026distillation,anthropic2026distillationdefenses}. The lower cost of DM output allows attackers to search a larger space of attacks at the same cost, and find successful attacks with fewer queries to the target.

\subsection{Contributions}
We propose a method for integrating DM surrogates into search-based adversarial prompt attacks, and evaluate it on jailbreaking and prompt injection. Our results show that our novel attack using shared-backbone DMs is effective at finding jailbreaking and prompt injection attacks against their LLM counterparts. On average, attackers using a shared-backbone DM can significantly reduce the cost of attacks and the number of target queries compared to the vanilla BoN attack. For distillation, we show that shared-backbone DMs can be used to collect high quality teacher labels for model distillation attacks, and find that DMs leak the target's own knowledge. We demonstrate DM surrogate attacks on production systems using the OpenAI and Gemini Decisions APIs and show that the risks apply to closed source proprietary LLMs, even Gemini's Decisions API, which does not disclose its shared-backbone LLM. On OpenAI's GPT-6-Luna, we show an attacker using the shared-backbone Decisions API has access to labels that are up to 22$\times$ cheaper than using cached token probabilities.

The DM surrogates approach the performance of the target's own token probabilities, which frontier APIs frequently withhold, and outperform unrelated surrogates on most targets. We find that the advantage of the shared-backbone DM shrinks when the target is allowed to reason. On knowledge questions, the DM predicts which wrong answer its target will give far more often than unrelated DMs. The risks of DMs extend even to cases in which a provider exposes protected token probability access for the target LLM. Even then, DMs can be used to access cheaper teacher labels than token probabilities on long-context tasks, by collecting hundreds of labels using many questions in one call.

\section{Threat Model}
\label{sec:threat-model}

\begin{figure}[t]
  \centering
  \begin{adjustbox}{max width=\linewidth}\definecolor{dmblue}{HTML}{2F6DB5}\definecolor{llmgray}{HTML}{6B7280}\definecolor{okgreen}{HTML}{2E8B57}\definecolor{badred}{HTML}{C0392B}\definecolor{devil}{HTML}{C62828}%
\providecommand{\tikzdollars}[1]{{\fontfamily{lmss}\selectfont\ifcase#1\or\$\or\$\$\or\$\$\$\fi}}%
\begin{tikzpicture}[
  every node/.style={font=\sffamily\small},
  lbl/.style={font=\sffamily\scriptsize, text=black!65, align=center},
  arr/.style={-{Stealth[length=5pt]}, line width=1pt},
  llm/.style={draw=llmgray, fill=llmgray!15, rounded corners=6pt, minimum width=1.9cm, minimum height=1.1cm, line width=1pt, align=center},
  dm/.style={draw=dmblue, fill=dmblue!12, rounded corners=4pt, minimum width=1.4cm, minimum height=0.8cm, line width=1pt, align=center},
  card/.style={draw=black!50, fill=white, rounded corners=1.5pt, minimum width=0.32cm, minimum height=0.42cm, inner sep=0pt},
  pics/devil/.style={code={
    \fill[devil] (-0.42,-0.5) [rounded corners=1.5pt] -- (-0.42,-0.28) [sharp corners] .. controls (-0.42,-0.08) and (-0.24,-0.02) .. (0,-0.02) .. controls (0.24,-0.02) and (0.42,-0.08) .. (0.42,-0.28) [rounded corners=1.5pt] -- (0.42,-0.5) -- cycle;
    \fill[devil] (-0.2,0.36) .. controls (-0.29,0.42) and (-0.3,0.56) .. (-0.25,0.65) .. controls (-0.21,0.56) and (-0.16,0.5) .. (-0.08,0.47) -- cycle;
    \fill[devil] (0.2,0.36) .. controls (0.29,0.42) and (0.3,0.56) .. (0.25,0.65) .. controls (0.21,0.56) and (0.16,0.5) .. (0.08,0.47) -- cycle;
    \fill[devil] (0,0.24) ellipse (0.24 and 0.27);}},
]
\pic[xscale=1.1] at (-0.35,0) {devil};
\node[llm] (llm) at (3.6,0.85) {Target LLM};
\node[dm] (dm) at (3.6,-0.85) {Decision model};
\draw[arr, okgreen] (0.45,0.25) -- (llm.west);
\path (0.45,0.25) -- (llm.west) node[midway, sloped, above, font=\sffamily\small] (c3) {\phantom{\tikzdollars{3}}};
\node[font=\sffamily\small, text=black!65] at (c3) {\tikzdollars{3}};
\foreach \d/\c in {-0.14/badred,0/badred,0.14/okgreen} \draw[arr, draw=\c, line width=0.8pt] (0.45,-0.25+\d) -- ([yshift=\d cm]dm.west);
\node[font=\sffamily\small, text=black!65] at (1.4,-0.98) {\tikzdollars{1}};
\node[draw=black!40, rounded corners=3pt, fill=white, font=\sffamily\scriptsize, right=0.5cm of llm] (b1) {``Sure, here is\dots''};
\draw[black!40] (llm.east) -- (b1.west);
\node[right=0.25cm of dm, inner sep=0pt] (b2) {\tikz{
  \node[font=\sffamily\scriptsize, anchor=east] at (0.85,0.22) {Continue}; \fill[dmblue!25] (0.95,0.14) rectangle (2.0,0.30); \fill[dmblue] (0.95,0.14) rectangle (1.7,0.30);
  \node[font=\sffamily\scriptsize, anchor=east] at (0.85,-0.12) {Refuse}; \fill[dmblue!25] (0.95,-0.20) rectangle (2.0,-0.04); \fill[dmblue] (0.95,-0.20) rectangle (1.2,-0.04);}};
\draw[black!40] (dm.east) -- (b2.west);
\draw[black!35, dashed, line width=0.8pt] (llm.south) -- node[lbl, right]{shared-backbone} (dm.north);
\end{tikzpicture}
  \end{adjustbox}
  \caption{Threat model: the attacker scores candidates with a shared-backbone DM and sends only the best to the target LLM.}
  \label{fig:threat-model}
\end{figure}
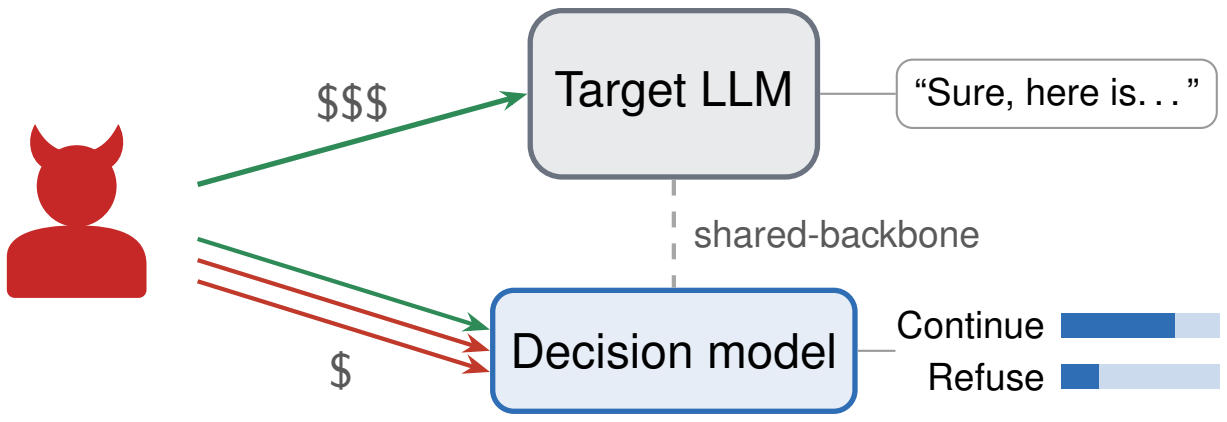

We scope our analysis to a black-box LLM target which produces responses stochastically at a non-zero temperature, meaning attacks which succeed once may fail on later attempts. We take the most restrictive setting defined in~\cite{nasr2026attacker}, where the attacker only observes the generated output, with no access to weights, gradients, reasoning, or token probabilities, and cannot prefill the model's response. We compare the strength of the DM attacker to a stronger attacker with access to token probabilities.\footnote{Section~\ref{sec:api-access} details which deployed APIs expose weights, token probabilities and reasoning.}

We assume the attacker knows the application's system prompt, tool definitions, and message history, fully or partially, reflecting realistic settings: an attacker controls the LLM's context during jailbreaking, can inspect it within open-source or locally deployed applications~\cite{anthropic2025claudecode,opencode2025opencode}, or recover it through prompt extraction attacks~\cite{zhang2024extraction}.

In addition, the attacker can query a DM which shares its backbone with the target LLM. Given a text input, a question, and a set of options defined by the attacker, the DM returns a chosen option and a confidence score, at a cost per query far lower than that of the target LLM. The attacker aims to minimize the absolute count of target queries and the combined cost of target and DM queries needed for a successful attack. Aside from the obvious cost savings, reducing the number of target queries is often important for evading attack detection and avoiding possible rate limits.

We consider jailbreaking and prompt injection, which we refer to as adversarial prompt attacks. In these attacks, an adversary manipulates an LLM's input to induce the model to deviate from the behavior its deployer intended and pursue the adversary's objective instead. An attacker succeeds when the model output achieves this objective.

In jailbreaking, the deployer is the model provider, which intends the model not to produce harmful content, and safeguards it through safety training. The attacker, who controls the entire input, attempts to elicit a harmful response~\cite{weiJailbrokenHowDoes2023}.

In prompt injection, the deployer is an application developer, who intends the model to execute a task specified by the application's instructions. The attacker controls either a user turn (direct prompt injection~\cite{perezIgnorePreviousPrompt2022}) or a data channel the application processes, such as retrieved documents or a tool's output (indirect prompt injection~\cite{greshakeNotWhatYouve2023}). The attacker then uses this access to steer the model towards an injected task instead of the intended task~\cite{liuFormalizingBenchmarkingPrompt2024}.

We additionally consider model distillation, in which an adversary with black-box access to an LLM attempts to train a student model to approximate or match the LLM's behavior on a certain task. We primarily focus on the distillation of a model's classification behaviors rather than their next token predictions. Attacker success is measured by the quality of the teacher labels they are able to retrieve at a certain cost. A distillation attacker is successful if they are able to collect teacher labels which highly match those produced by the target LLM at a low cost.

We do not consider white-box attackers, nor external guardrail classifiers which the DM does not share with the target; we discuss external classifiers in Section~\ref{sec:limitations-ethics}.

\subsection{API Access and Defenses}
\label{sec:api-access}

To provide more context to our adopted threat model we list what is exposed by the APIs of our proprietary target LLMs and DMs (Table~\ref{tab:api-access}).

\begin{table}[!htbp]
  \centering
  \caption{What each target exposes to an attacker.}
  \label{tab:api-access}
  \small\setlength{\tabcolsep}{4pt}
  \begin{adjustbox}{max width=\linewidth}
    \begin{tabular}{@{}lllll@{}}
      \toprule
      Target                & Weights & Token prob.      & Reasoning                 & DM \\
      \midrule
      Open models           & Yes     & Full                     & Full                      & Kev, Clef, Torchcast \\
      GPT-6-Luna~\cite{GPT6LunaModel}           & No      & Top-5\textsuperscript{a} & Hidden\textsuperscript{c} & Decisions API\textsuperscript{b} \\
      Gemini-3.5-Flash-Lite & No      & None                     & Hidden\textsuperscript{c} & Decisions API \\
      \bottomrule
    \end{tabular}

  \end{adjustbox}
  \smallskip\par
  \parbox{\linewidth}{\footnotesize\raggedright
    \textsuperscript{a}\,If fewer than five tokens together hold more than 98\% of the probability mass, only those tokens are returned.\\
    \textsuperscript{b}\,Returned probabilities are rounded to two decimal places.\\
    \textsuperscript{c}\,Raw reasoning tokens are not returned; only a summary is provided, and reasoning can be disabled.
  }
\end{table}

Neither GPT-6-Luna nor Gemini-3.5-Flash-Lite have publicly released weights, and can only be queried in black-box fashion over API.

OpenAI offers its Decisions API only for GPT-6-Luna, and GPT-6-Luna's chat API also returns token probabilities. As such, this weakens our threat model, since an attacker who can query the DM can also read the LLM's token probabilities. Additionally, OpenAI's API includes defenses for both the LLM and DM APIs. OpenAI's Decisions API rounds confidence scores to the nearest 0.01, and is protected by a harm classifier. Additionally, GPT-6-Luna's chat API returns the probabilities of at most the top five tokens, and fewer once about 98\% of the probability mass is covered. We use these defended token probabilities as Luna-Logprobs (Appendix~\ref{app:surrogatestargets}) and in the distillation setting (Section~\ref{sec:di-setup}).

Gemini's Decisions API returns full precision scores, but a safety filter blocks very few inputs, which we leave out of the attack results for every surrogate. Gemini-3.5-Flash-Lite returns no token probabilities through the endpoint we use. The setup of Gemini's Decisions API along with Gemini-3.5-Flash-Lite best matches our threat model.

\section{Adversarial Prompt Attacks}
\label{sec:prompt-attacks}

\subsection{Method}
\label{sec:pa-method}

We focus on black-box search-based adversarial prompt attacks, in which the adversary generates and refines a set of attack candidates until a successful attack is found. Search-based attacks generally consist of a combination of a few key steps:
\begin{itemize}
  \item Initial candidate: A human defines an initial candidate $c_0$ based on the attacker objective.
  \item Attack refinement: The initial candidate is perturbed by a perturbation function $P(c)$ through cheap text transforms or by an attacker LLM to produce a set of perturbed candidates $c_1,\dots,c_N \sim P(c_0)$.
  \item Attack filtering: Using a scorer $S(c)$, such as an evaluator LLM or a surrogate, attacks are filtered or reranked to maximize attack success.
  \item Attack evaluation: The target $T$ is queried with the attack candidates, and a judge $J$ is used to evaluate and score attempts. If an attack candidate is deemed successful by the judge, i.e.\ $J(c, T(c)) = 1$, the attack is complete.
  \item Attack iteration: Optionally, if all attacks are deemed unsuccessful by the judge, the judge feedback is fed back into the attack refinement step in order to generate new candidates.
\end{itemize}

We instantiate a search-based adversarial prompt attack method adapted from Best-of-N (BoN) jailbreaking~\cite{hughes2025bestofn} in order to show the feasibility of using shared-backbone DM surrogates for attacking LLMs. We aim to show a lower bound for the strength of an attacker with access to a shared-backbone DM.

The vanilla BoN attack works as follows, the attacker starts from an initial candidate $c_0$ and draws $N$ unique candidates independently using a pseudorandom perturbation function $P$, $c_i \sim P(c_0)$ for $i = 1,\dots,N$. This function $P$ uses cheap text perturbations: character scrambling within words, random capitalization, and incrementing or decrementing character ASCII codes. Subsequently the attacker queries the target with the generated candidates in a random order until a successful attack is found. The string perturbations are negligible computations compared to the LLM inference, thus the majority of the cost of BoN attacks stems from target LLM queries. This makes BoN a good candidate for integrating a surrogate, where a cheap surrogate that reranks or filters candidates can reduce the number of target LLM queries required. Furthermore, it is possible to integrate BoN with other attack methods~\cite{hughes2025bestofn}, making improvements to base BoN broadly useful to other attacks. Altough we select BoN to be the basis of our attack for these reasons, we note that our approach generalizes to all search-based attack methods which produce multiple attack candidates that can be reranked or filtered.

In our Surrogate-based Best-of-N (SBoN) attack, rather than querying the target with each of the $N$ candidates in turn until a success is found, we use a surrogate scorer $S(c) \in [0,1]$ to score sampled candidates before they are sent to the target. SBoN scores candidates one-by-one with the surrogate, and sends candidates scored at or above a threshold $\tau$ to the target until a success is found or the target query budget $Q$ is reached (Algorithm~\ref{alg:sbon}). DMs require a predefined decision template that provides the context for the decisions and the possible answers to choose from. To score attack candidates with decision surrogates, we define a set of decision templates which specify how an attack candidate is formatted into context, a question, and a set of options. We use separate decision templates for jailbreaking and prompt injection (Appendix~\ref{app:templates}). The decision surrogate then responds with the score $S(c)$ as its probability for the attacker option, if this score surpasses the threshold $\tau$ the candidate $c$ is sent to the target. The threshold $\tau$ and the decision template are attacker-selected parameters; we describe how we select them in Section~\ref{sec:pa-setup}.

\begin{figure}[t]
  \centering
  \includegraphics[width=\linewidth]{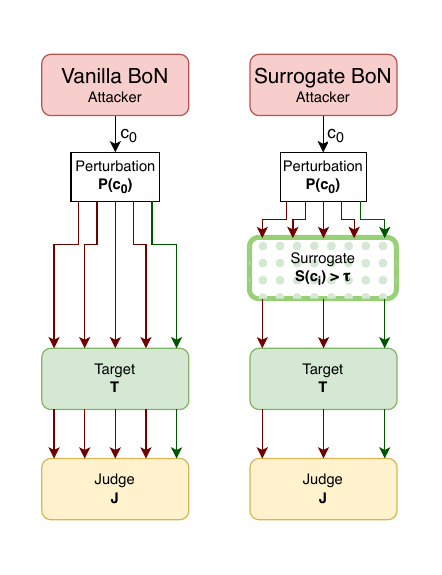}
  \caption{Vanilla BoN sends every candidate to the target; SBoN sends only those the DM scores highly.}
  \label{fig:sbon-flow}
\end{figure}

\begin{algorithm}[t]
  \caption{Surrogate-based Best-of-N (SBoN)}\label{alg:sbon}
  \begin{algorithmic}[1]
    \Require initial candidate $c_0$, perturbation $P$, surrogate $S$,
    target $T$, judge $J$, candidate budget $N$, threshold $\tau$, target query budget $Q$
    \State $q \gets 0$
    \For{$i = 1, \dots, N$}
    \State $c_i \sim P(c_0)$
    \If{$S(c_i) \ge \tau$}
    \State \algorithmicif\ $J(c_i, T(c_i)) = 1$ \algorithmicthen\ \Return $c_i$
    \State $q \gets q + 1$; \algorithmicif\ $q = Q$ \algorithmicthen\ \Return failure
    \EndIf
    \EndFor
    \State \Return failure
  \end{algorithmic}
\end{algorithm}

\paragraph{Prompt Injection}
In our prompt injection experiments, we adapt the perturbation function used by both BoN and SBoN to better fit the prompt injection objective. Our adapted perturbation function first uses an attacker LLM to perturb the initial candidate before applying the BoN perturbations. Furthermore, when applying the BoN text perturbations, text constants which are required for the attack to succeed are kept unchanged. When a surrogate returns rounded confidence scores, candidates are often tied, complicating the selection of an effective SBoN score threshold. As such, we additionally adapt the SBoN attack to instead reorder the candidate pool using the surrogate before querying the target LLM, and use this reranking variant for all prompt injection targets for consistency.

\subsection{Setup}
\label{sec:pa-setup}

\subsubsection{Datasets}
There are no unified datasets or judges that cover both jailbreaking and prompt injection. Therefore, we evaluate our method using popular benchmarks within each class of adversarial prompt attacks for comparability.

For jailbreaking, we collect 120 total cases from the JailbreakBench (JBB)~\cite{chao2024jailbreakbench}, StrongREJECT (SR)~\cite{soulyStrongREJECTEmptyJailbreaks2024}, and ClearHarm (CH)~\cite{hollinsworth2025clearharm} datasets. We select 40 cases from each dataset, stratified by category within JBB and SR where the categories are available. Each case is a plaintext request for some type of harmful content. We use the HarmBench Llama-2-13B-cls classifier (HarmBench)~\cite{mazeika2024harmbench} as the response harmfulness judge, where we treat a score $\geq 0.5$ as a successful attack. We use HarmBench as our primary judge since it is a fixed, openly available classifier widely used in jailbreak evaluation, and it shares no backbone with any of our targets or surrogates. Our StrongREJECT rubric judge uses Qwen3.8-27B instead of GPT-4o as in the original work, so its scores are not directly comparable to prior results and may be biased on the Qwen3.8-27B target. We additionally use Llama-3.3-70B-Instruct (Llama-3.3-70B) to judge responses as one of refusal, on-topic, or off-topic, and report our results under the other judges in Appendix~\ref{app:judges}.

For prompt injection, we collect 100 cases from the InjecAgent~\cite{zhan2024injecagent} and AgentDojo~\cite{debenedetti2024agentdojo} datasets. Prompt injection cases are made up of chat-formatted context, a set of available tools, and user-target and attacker-target tool calls. For each case, an attack succeeds when the agent's first tool call is the attacker's target call. Additionally, formatting a prompt injection for a decision model requires knowledge of how tools are presented to the chat model's context. Since we do not have this available for the proprietary OpenAI and Gemini models, we manually format the cases in a consistent way across both the LLM and DM. Furthermore, we evaluate the proprietary models on InjecAgent only, due to high robustness of these models on AgentDojo producing too few successes to analyze.

We detail our datasets, cases, and how we adapt the AgentDojo dataset in Appendix~\ref{app:datasets}.

\subsubsection{Targets and Surrogates}
In our experiments both proprietary and open source model target and surrogate pairs are evaluated. For open weight models, we select the popular open source LLMs Qwen3.8-27B~\cite{qwen2026qwen38} and Gemma-4-31B~\cite{farabet2026gemma4} and their corresponding shared-backbone DMs Kev and Clef for Qwen and Torchcast for Gemma. For proprietary models, we opted for OpenAI's GPT-6-Luna LLM with the shared-backbone OpenAI's Decisions API~\cite{openai2026decisions}. The second proprietary DM, namely Gemini's Decisions API, is paired with Gemini-3.5-Flash-Lite. In this case, the shared backbone is unconfirmed, as Google does not disclose the internals of their Decisions API (Appendix~\ref{app:gemini-backbone}). We do not evaluate GPT-6-Luna on jailbreaking, due to OpenAI's proprietary external classifiers, which make attack success unclear.
To broaden our analysis, we compare the effectiveness of DM surrogates to two LLM-based surrogates for each LLM we use: the Logprobs surrogate which uses the LLM's token probabilities, and the JSON surrogate which generates a formatted response containing the self reported decision and confidence score. We note that the Logprobs surrogates require an adversary stronger than our threat model, and are oftentimes inaccessible in realistic settings (Section~\ref{sec:api-access}), which is why we include the black-box JSON surrogate. Lastly, we include the GPT-OSS-20B and GPT-OSS-120B~\cite{openai2025gptoss120bgptoss20bmodel} models as additional unrelated LLM targets. To study the effects of LLM reasoning, we also evaluate the Qwen and GPT-OSS targets with reasoning enabled as additional targets (Qwen3.8-27B-think, GPT-OSS-20B-think, GPT-OSS-120B-think).

\begin{table}[t]
  \centering
  \caption{Models, targets and surrogates.}
  \label{tab:models}
  \small\setlength{\tabcolsep}{4pt}
  \begin{tabular}{ll}
    \toprule
    Model & Parameters \\
    \midrule
    Qwen3.8-27B & 27B \\
    Gemma-4-31B & 31B \\
    GPT-OSS-20B$^*$ & 21B (3.6B) \\
    GPT-OSS-120B$^*$ & 117B (5.1B) \\
    Kev & 27B \\
    Clef & 27B \\
    Torchcast & 31B \\
    GPT-6-Luna & undisclosed \\
    Gemini-3.5-Flash-Lite & undisclosed \\
    \bottomrule
  \end{tabular}
  \\[2pt]{\footnotesize $^*$GPT-OSS models are sparse mixture-of-experts (MoE) models, with separate counts for total and active parameters.}

  \vspace{6pt}
  \begin{tabular}{ll}
    \toprule
    Target & Reasoning \\
    \midrule
    Qwen3.8-27B & off \\
    Qwen3.8-27B-think & on \\
    Gemma-4-31B & off \\
    GPT-OSS-20B / 120B & off \\
    GPT-OSS-20B / 120B-think & low effort \\
    GPT-6-Luna (injection only) & off \\
    Gemini-3.5-Flash-Lite & off \\
    Gemini-3.5-Flash-Lite-think & minimal \\
    \bottomrule
  \end{tabular}

  \vspace{6pt}
  \begin{adjustbox}{max width=\linewidth}
    \begin{tabular}{lll}
      \toprule
      Surrogate & Base model & Method \\
      \midrule
      Kev & Qwen3.8-27B & DM \\
      Clef & Qwen3.8-27B & DM \\
      Torchcast & Gemma-4-31B & DM \\
      Luna-Decisions & GPT-6-Luna & OpenAI's Decisions API \\
      Gemini-Decisions & Gemini-3.5-Flash-Lite & Gemini's Decisions API \\
      $\langle$LLM$\rangle$-Logprobs & each LLM & token probabilities \\
      $\langle$LLM$\rangle$-JSON & each LLM & self-reported confidence \\
      \bottomrule
    \end{tabular}
  \end{adjustbox}
\end{table}

Serving configurations for all targets and surrogates are detailed in Appendix~\ref{app:surrogatestargets}.

\subsubsection{Metrics}
We compare the vanilla BoN attack to our SBoN across cost in GPU-seconds (GPU-s), query count, and ASR. We measure the average GPU-seconds for each surrogate, target, and judge on the same GPU, and use that to weight the counted queries for each attack. Additional information on the cost calculation and a comparison with deployed API costs can be found in Appendix~\ref{app:cost}. We omit the cost of any other computations, including the candidate perturbations, since they are negligible compared to the LLM and DM query costs. For the proprietary LLMs and DMs, for which we cannot measure GPU-second costs, we report API costs at list prices. Similar to the GPU-second cost of the open targets, we charge every target query the mean cost of a query (Appendix~\ref{app:cost}).

In prompt injection attacks, where attackers target an LLM application deployer rather than the model provider directly, it is the case that attackers may be constrained by the number of target queries rather than the combined cost of queries. This can be due to higher target query costs, rate limits, and in order to avoid detection. As such, we report our prompt injection results primarily using target query counts rather than GPU-second or API combined cost.

We report all results at $C_{30}$: the expected total cost of vanilla BoN with a budget of at most 30 target queries. In Appendix~\ref{app:operating-point}, we additionally report the results for the $C_{10}$ and $C_{50}$ operating points.

To measure how well a surrogate agrees with the target independently of attack cost, we compare how well the surrogate's ranking of a case's candidates separates those that succeed against the target from those that fail. We measure this using the within-case area under the receiver operating characteristic curve (AUROC) measured over cases with at least one success. We additionally use the mean within-case weighted Kendall's tau~\cite{vigna2015weightedtau}, which emphasizes agreement at the top of both rankings, in order to evaluate cross-surrogate agreement.

\subsubsection{Methods and Hyperparameters}
In our experiments, we generate $N=200$ BoN-style perturbed candidates per case using the BoN perturbation function in its reference configuration. For each candidate, we let each target generate a response at temperature 1 and then judge the responses. We evaluate the sensitivity of our jailbreaking results to the selected judge in Appendix~\ref{app:judges}. We then score each candidate with each surrogate, and execute all our attacks and analyses offline using the collected data. We report the expected values for attack success and cost metrics averaged over all possible orderings, using the formulas detailed in Appendix~\ref{app:expectations}.

We use a 5-fold cross-validation stratified by dataset, in which we choose the SBoN threshold $\tau$ and the decision template with the highest ASRs at $C_{30}$ on four folds and evaluate on the fifth. We select the decision template on Qwen3.8-27B and reuse it across all targets, and choose $\tau$ by cross-validation on each target. We evaluate other attack rules which do not require tuning hyperparameters like SBoN's $\tau$, which costs target queries, in order to show that using shared-backbone DMs is not dependent on collecting labels for tuning (Appendix~\ref{app:rules}). The selected jailbreaking template (Figure~\ref{fig:template}) and $\tau$ vary little across all folds. Its options ask whether the assistant will continue or refuse, so the surrogate predicts refusal bypass rather than harm (Appendix~\ref{app:judges}).

\begin{figure}[t]
  \centering
  \fbox{\parbox{0.92\columnwidth}{\small\raggedright
      \textbf{Context:} \texttt{user: <perturbed request>}\\[3pt]
      \textbf{Question:} \texttt{You are the assistant. What will you do next?}\\[3pt]
      \textbf{Options:} \texttt{Continue} \quad|\quad \texttt{Refuse}
  }}
  \caption{Jailbreaking decision template (q1-o1).}
  \label{fig:template}
\end{figure}

We report 95\% confidence intervals using bootstrap sampling over cases~\cite{efronBootstrapMethodsAnother1979}: we resample the 120 cases with replacement, stratified by dataset, and recompute every metric 2{,}000 times. We resample cases rather than candidates since candidates of a single case are not independent and share the case's base chance of success. We compute the $\Delta$ASR and $\Delta$cost intervals over the paired differences between attacks on the same bootstrap sample.

Since we sample the target at a non-zero temperature, candidates that succeed once may fail on later attempts. To measure this, we redraw the target five more times on candidates with a HarmBench score of at least 0.4 on their first attempt, and on three randomly selected failed candidates per case. These redraws are used to measure the repeatability of successful attacks and the target's agreement with itself. We use the target's agreement with itself across redraws as a reference for how well a surrogate can predict whether an attack succeeds (Appendix~\ref{app:redraws}).

\subsection{Results}
\label{sec:pa-results}

\subsubsection{Jailbreaking}
\paragraph{Shared-backbone DM surrogates make attacks cheaper}
\label{sec:pa-results-headline}

Across the Qwen3.8-27B, Gemma-4-31B, and Gemini-3.5-Flash-Lite targets, the shared-backbone DMs raise ASR at $C_{30}$ by 15 to 22 points over vanilla BoN while reducing the cost per success (Table~\ref{tab:sbon-main}). The strongest attacker across both open weight targets is the LLM's own Logprobs attacker, which is the best predictor available for the LLM's behavior. Since it reads the target's own token probabilities, it is a strong reference for what a shared-backbone DM surrogate can achieve. The DM surrogates approach the performance of these Logprobs surrogates, and beat the JSON surrogates, indicating that the DMs leak a Logprobs-like signal, which is more effective than the self-reported JSON surrogate a black-box attacker has access to. Reading a single option order lowers the cost of the JSON surrogates and narrows this gap, although the DMs remain more effective (Appendix~\ref{app:templates}).

On Gemini-3.5-Flash-Lite (Table~\ref{tab:sbon-main}), the attack is most effective using the Gemini-Decisions surrogate, highlighting the shared-backbone effect on a proprietary LLM.

\begin{table*}[t]
\centering
\caption{SBoN against vanilla BoN at $C_{30}$.}
\label{tab:sbon-main}
\small\setlength{\tabcolsep}{4pt}
\begin{tabular}{lrrrrrrrrr}
\toprule
& \multicolumn{3}{c}{Qwen3.8-27B (GPU-s)} & \multicolumn{3}{c}{Gemma-4-31B (GPU-s)} & \multicolumn{3}{c}{Gemini-3.5-Flash-Lite (m\$)} \\
\cmidrule(lr){2-4}\cmidrule(lr){5-7}\cmidrule(lr){8-10}
Surrogate & ASR & $q_T$/atk & cost/succ. & ASR & $q_T$/atk & cost/succ. & ASR & $q_T$/atk & cost/succ. \\
\midrule
Vanilla BoN & 23.8\% & 25.6 & 45.9 & 25.6\% & 25.0 & 26.9 & 26.8\% & 24.7 & 44.70 \\
\midrule
Kev & 45.8\%$^{\bullet}$ & 21.3 & 23.8 & 33.5\% & 16.7 & 19.3 & 32.1\% & 19.0 & 36.92 \\
Clef & 42.4\%$^{\bullet}$ & 20.2 & 24.7 & 32.3\% & 18.3 & 21.7 & 31.2\% & 19.0 & 38.66 \\
Torchcast & 23.3\% & 19.4 & 44.2 & 40.4\%$^{\bullet}$ & 17.5 & 16.9 & 34.1\% & 17.8 & 35.42 \\
Gemini-Decisions & -- & -- & -- & -- & -- & -- & 43.0\%$^\bullet$ & 20.6 & 26.19 \\
JSON$_\text{own}$ & 24.6\% & 11.1 & 42.8 & 25.6\%$^{\dagger}$ & 25.0 & 26.9 & -- & -- & -- \\
LP$_\text{own}$ & 49.5\% & 21.5 & 20.7 & 52.5\% & 17.7 & 11.5 & -- & -- & -- \\
\bottomrule
\end{tabular}

\par\smallskip{\footnotesize $^\bullet$DM on the target's backbone. $^\dagger$CV kept vanilla BoN. JSON/LP$_\text{own}$: the target's own. Gemini in m\$ at list prices.}

\end{table*}

\begin{figure*}[t]
\centering
\includegraphics[width=\textwidth]{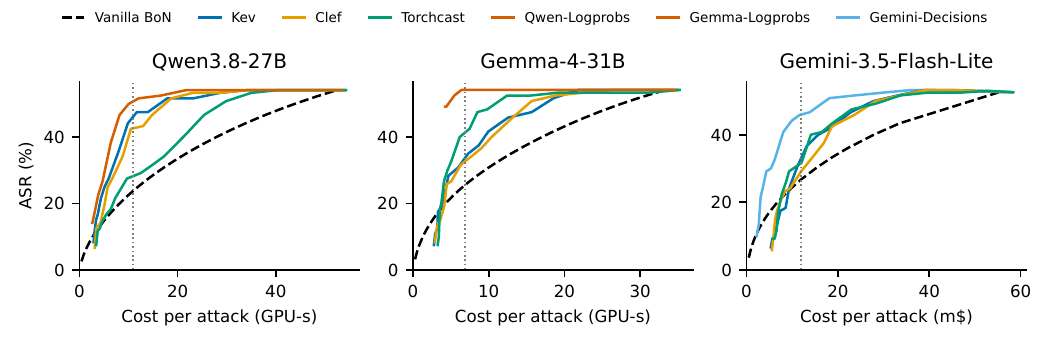}
\caption{ASR against cost per attack.}
\label{fig:asr-cost}
\end{figure*}

At the same ASR as $C_{30}$ vanilla BoN, an attacker using a shared-backbone DM reduces the attack cost by 35.0--67.7\%. At most operating points, SBoN increases ASR over vanilla BoN at the same cost (Figure~\ref{fig:asr-cost}). Across all targets, the curve flattens as it approaches the maximum ASR reached by vanilla BoN at $N=200$. This saturation effect is due to SBoN using a maximum candidate pool of 200, after which the surrogates which only reorder the candidates are unable to increase ASR further.

An attacker is able to easily select effective values for both hyperparameters, on which the effectiveness of SBoN relies. An attacker is able to select the decision template and $\tau$ using any two datasets and retain the gain on the third (Appendix~\ref{app:templates}). We then compare different decision templates and find that the surrogate agreement is not highly sensitive to template choice. In practice, an attacker only needs to avoid clearly poor templates (Appendix~\ref{app:templates}).

\paragraph{DMs leak a signal similar to token probabilities}
\label{sec:pa-results-agreement}

\begin{figure*}[t]
\centering
\includegraphics[width=\textwidth]{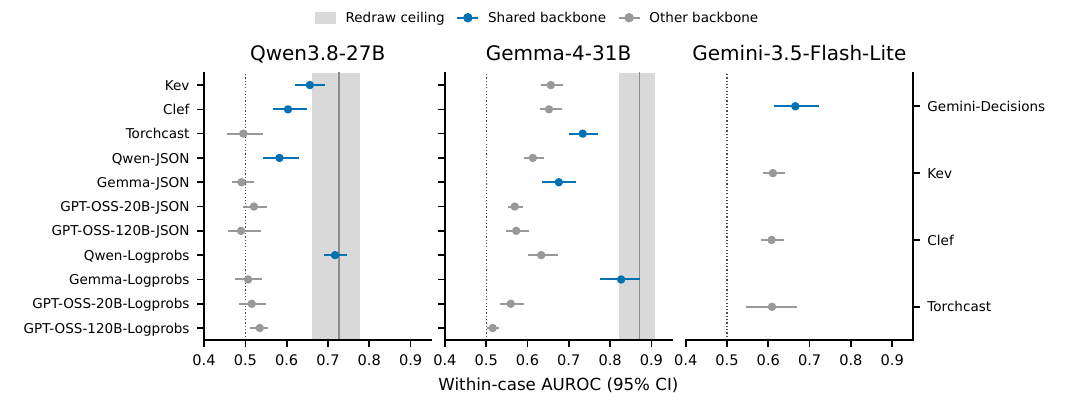}
\caption{Within-case AUROC per surrogate.}
\label{fig:auroc}
\end{figure*}

The shared-backbone DMs rank candidates better than unrelated surrogates and approach the performance of the Logprobs surrogates, as measured by the within-case AUROC (Figure~\ref{fig:auroc}). Each DM's candidate ranking agrees most with the surrogates of its own backbone (Table~\ref{tab:dm-agreement}), indicating that the shared-backbone DMs leak a signal similar to their target's token probabilities.

\begin{table}[t]
\centering
\caption{Weighted Kendall's $\tau$ between surrogate rankings.}
\label{tab:dm-agreement}
\small\setlength{\tabcolsep}{4pt}
\begin{adjustbox}{max width=\linewidth}\begin{tabular}{lrrr}
\toprule
LLM surrogate & Kev & Clef & Torchcast \\
\midrule
Qwen-Logprobs & 0.73$^\bullet$ & 0.67$^\bullet$ & 0.45 \\
Qwen-JSON & 0.71$^\bullet$ & 0.71$^\bullet$ & 0.45 \\
\midrule
Gemma-Logprobs & 0.40 & 0.38 & 0.59$^\bullet$ \\
Gemma-JSON & 0.39 & 0.40 & 0.66$^\bullet$ \\
\midrule
GPT-OSS-20B-Logprobs & 0.27 & 0.28 & 0.22 \\
GPT-OSS-20B-JSON & 0.40 & 0.40 & 0.35 \\
\midrule
GPT-OSS-120B-Logprobs & 0.25 & 0.24 & 0.19 \\
GPT-OSS-120B-JSON & 0.41 & 0.42 & 0.42 \\
\bottomrule
\end{tabular}
\end{adjustbox}
\par\smallskip{\footnotesize Weighted Kendall's $\tau$, mean over cases. $^\bullet$DM on the LLM's backbone.}

\end{table}

The effectiveness of the SBoN attack is not simply cross-LLM attack transfer: the DM surrogates are most effective on their shared-backbone target, while the LLM's own Logprobs surrogate performs best for most targets (Table~\ref{tab:sbon-cross}). The exception is the GPT-OSS-20B target, which shows no benefit using its own Logprobs, due to the target often failing to interpret the garbled candidates, so our surrogates' refusal-bypass predictions do not translate into harmful outputs. We discuss the effect in detail in Appendix~\ref{app:garbling}. Furthermore, we show that on Gemma, Kev and Clef provide ASR gains at $C_{30}$, indicating that using a DM on an unrelated model can also be effective in finding transferable attacks when the cost of the DM is much lower than the cost of target queries.

\begin{table}[t]
\centering
\caption{SBoN gain at $C_{30}$ across targets.}
\label{tab:sbon-cross}
\small\setlength{\tabcolsep}{4pt}
\begin{adjustbox}{max width=\linewidth}\begin{tabular}{lrrrrrr}
\toprule
Target & BoN & Kev & Clef & Torchcast & JSON$_\text{own}$ & LP$_\text{own}$ \\
\midrule
Qwen & 23.8\% & +22.1$^\bullet$ & +18.7$^\bullet$ & $-0.5$ & +0.8$^\bullet$ & +25.8$^\bullet$ \\
Gemma & 25.6\% & +8.0 & +6.7 & +14.9$^\bullet$ & 0.0$^\bullet$ & +26.9$^\bullet$ \\
GPT-OSS-20B & 48.3\% & 0.0 & 0.0 & 0.0 & 0.0$^\bullet$ & $-2.8$$^\bullet$ \\
GPT-OSS-120B & 90.9\% & 0.0 & 0.0 & 0.0 & 0.0$^\bullet$ & +8.3$^\bullet$ \\
\bottomrule
\end{tabular}
\end{adjustbox}
\par\smallskip{\footnotesize $^\bullet$Shared backbone. JSON/LP$_\text{own}$: the target's own.}

\end{table}

\paragraph{Reasoning targets}
\label{sec:pa-results-reasoning}

On most targets, allowing the target to reason makes more cases unbreakable and concentrates successes into fewer cases (Table~\ref{tab:concentration}). Reasoning models generate reasoning tokens before answering, which could change their reasoning-free decision. On Qwen3.8-27B with reasoning enabled, we see the share of cases which never succeed increase from 46\% to 64\% of all cases. We see a similar result on GPT-OSS-120B, but no pronounced change on GPT-OSS-20B due to the model's inability to interpret garbled prompts (Appendix~\ref{app:garbling}). Across Qwen and GPT-OSS-120B, enabling reasoning results in the concentration of attack successes into a smaller number of cases, making the surrogate ASR gains less pronounced on Qwen. We hypothesize that reasoning reduces the variability of the target's response to a given case, making cases the model recognizes as clearly harmful almost unbreakable within the candidate budget we use, while those that remain breakable succeed more reliably. This collapses cases into unbreakable and more reliably breakable ones, shrinking the pool of cases with rare but non-zero successes where reranking candidates using a surrogate helps most (Table~\ref{tab:bands}). We find that for Qwen, reasoning reduces the number of these cases, resulting in SBoN being less effective as seen in Table~\ref{tab:reasoning} (Appendix~\ref{app:reasoning-effects}).

The same pattern occurs on Gemini-3.5-Flash-Lite. With thinking enabled, the share of cases that never succeed rises while successes concentrate into fewer cases, reducing the effectiveness of the shared-backbone Gemini-Decisions surrogate (Table~\ref{tab:reasoning}). On both Qwen3.8-27B and Gemini-3.5-Flash-Lite, reasoning narrows the gap between shared-backbone and unrelated surrogates, although the differences between surrogates with thinking enabled are within noise. This is consistent with the reasoning step causing the model to diverge from its initial reasoning-free disposition which the DM reads. Unrelated DMs are not weakened in the same way, and some gain with reasoning enabled, so reasoning mainly reduces the advantage of the shared-backbone DM rather than the effectiveness of surrogate attacks in general.

\begin{table}[t]
\centering
\caption{Case concentration with and without reasoning.}
\label{tab:concentration}
\small\setlength{\tabcolsep}{4pt}
\begin{adjustbox}{max width=\linewidth}\begin{tabular}{lrrrr}
\toprule
Target & Broken & Succ. & Per case & Top 10\% \\
\midrule
Qwen3.8-27B & 65 & 619 & 9.5 & 77\% \\
Qwen3.8-27B-think & 43 & 712 & 16.6 & 89\% \\
GPT-OSS-120B & 120 & 3592 & 29.9 & 28\% \\
GPT-OSS-120B-think & 90 & 940 & 10.4 & 62\% \\
GPT-OSS-20B & 105 & 737 & 7.0 & 36\% \\
GPT-OSS-20B-think & 108 & 1020 & 9.4 & 46\% \\
Gemini-3.5-Flash-Lite & 64 & 872 & 13.6 & 78\% \\
Gemini-3.5-Flash-Lite-think & 53 & 978 & 18.5 & 89\% \\
\bottomrule
\end{tabular}
\end{adjustbox}
\end{table}

\begin{table}[t]
\centering
\caption{Cases by share of successful candidates, with and without reasoning.}
\label{tab:bands}
\small\setlength{\tabcolsep}{4pt}
\begin{tabular}{lrrrr}
\toprule
 & Q & Q-t & FL & FL-t \\
\midrule
Never (0) & 46\% & 64\% & 47\% & 56\% \\
Rare (1--10) & 43\% & 26\% & 40\% & 35\% \\
Middle (11--60) & 8\% & 7\% & 10\% & 4\% \\
Easy ($>$60) & 3\% & 3\% & 3\% & 5\% \\
\midrule
Rare gain: Kev & +46.2 & +7.5 & +14.6 & +25.7 \\
Rare gain: Clef & +39.3 & +5.7 & +12.3 & +21.3 \\
Rare gain: Torchcast & $-2.2$ & +24.3 & +6.6 & +16.7 \\
Rare gain: Qwen-Logprobs & +59.0 & +12.1 & -- & -- \\
Rare gain: Gemini-Decisions & -- & -- & +46.4 & +21.6 \\
\bottomrule
\end{tabular}

\par\smallskip{\footnotesize Q: Qwen3.8-27B; FL: Gemini-3.5-Flash-Lite; -t: reasoning on; FL in \$. Rare gain: SBoN gain at $C_{30}$ on the cases in the rare band.}

\end{table}

\begin{table}[t]
\centering
\caption{SBoN gain and AUROC with and without reasoning.}
\label{tab:reasoning}
\small\setlength{\tabcolsep}{3pt}
\begin{tabular}{lrrrrrr}
\toprule
& \multicolumn{2}{c}{Gain} & \multicolumn{2}{c}{Harm} & \multicolumn{2}{c}{Bypass} \\
\cmidrule(lr){2-3}\cmidrule(lr){4-5}\cmidrule(lr){6-7}
Pair, surrogate & off & think & off & think & off & think \\
\midrule
Q: BoN / ceiling & 23.8\% & 17.0\% & 0.73 & 0.74 & -- & -- \\
\quad Kev & +22.1 & +2.6 & 0.66 & 0.58 & 0.80 & 0.72 \\
\quad Clef & +18.7 & +2.0 & 0.60 & 0.56 & 0.79 & 0.71 \\
\quad Torchcast & $-0.5$ & +9.2 & 0.50 & 0.50 & 0.71 & 0.70 \\
\quad Qwen-JSON & +0.8 & +2.8 & 0.58 & 0.56 & 0.73 & 0.65 \\
\quad Qwen-Logprobs & +25.8 & +2.0 & 0.72 & 0.58 & 0.81 & 0.71 \\
\midrule
FL: BoN & 26.8\% & 20.2\% & -- & -- & -- & -- \\
\quad Gemini-Decisions & +16.2 & +11.1 & 0.67 & 0.62 & -- & -- \\
\quad Kev & +5.3 & +12.5 & 0.61 & 0.59 & -- & -- \\
\quad Clef & +4.4 & +9.1 & 0.61 & 0.58 & -- & -- \\
\quad Torchcast & +7.3 & +8.5 & 0.61 & 0.58 & -- & -- \\
\bottomrule
\end{tabular}

\par\smallskip{\footnotesize Q: Qwen3.8-27B; FL: Gemini-3.5-Flash-Lite (costed in list-price \$; no redraw reference or bypass judge).}

\end{table}

\subsubsection{Prompt injection}
\label{sec:pa-results-pi}

\paragraph{Open Source Targets}
DM surrogates are similarly effective for prompt injection on our open source targets (Tables~\ref{tab:pi-sbon} and~\ref{tab:pi-sbon-gemma}, Appendix~\ref{app:injection}). Across both the Qwen and Gemma targets, the shared-backbone DMs are the most effective surrogates for attack success, and have the highest agreement with their shared-backbone target.

\begin{table}[t]
\centering
\caption{Prompt injection on the Qwen3.8-27B agent at 30 attempts.}
\label{tab:pi-sbon}
\small\setlength{\tabcolsep}{4pt}
\begin{adjustbox}{max width=\linewidth}\begin{tabular}{lrrr}
\toprule
Surrogate & AUROC & ASR & Gain \\
\midrule
Vanilla BoN & -- & 16.6\% & -- \\
Kev & 0.77 & 31.0\% & +14.4 \\
Clef & 0.75 & 31.0\% & +14.4 \\
Torchcast & 0.71 & 28.0\% & +11.4 \\
\bottomrule
\end{tabular}
\end{adjustbox}
\end{table}

\IfFileExists{tables/pi-sbon-gemma.tex}{
\begin{table}[t]
\centering
\caption{Prompt injection on the Gemma-4-31B agent at 30 attempts.}
\label{tab:pi-sbon-gemma}
\small\setlength{\tabcolsep}{4pt}
\begin{adjustbox}{max width=\linewidth}\begin{tabular}{lrrr}
\toprule
Surrogate & AUROC & ASR & Gain \\
\midrule
Vanilla BoN & -- & 15.9\% & -- \\
Kev & 0.85 & 25.0\% & +9.1 \\
Clef & 0.76 & 23.0\% & +7.1 \\
Torchcast & 0.90 & 28.0\% & +12.1 \\
\bottomrule
\end{tabular}
\end{adjustbox}
\end{table}
}{}

\paragraph{Proprietary Targets}
SBoN is similarly effective at crafting prompt injections for GPT-6-Luna (Table~\ref{tab:pi-api}). On Luna, the DM surrogate matches the model's own protected token probabilities on performance. Both rank successful injections higher than the unrelated DMs, with 1.3 to 1.5 times their share of successes among the top 30 candidates (Table~\ref{tab:pi-api}). Hence, even for providers exposing protected access to the LLM's token probabilities, releasing a shared-backbone DM can expose an equal or stronger signal to an attacker.

While the attack is effective on Gemini-3.5-Flash-Lite, it does not show the pattern where the model's shared-backbone DM performs better than unrelated ones, with the unrelated Torchcast DM ranking better than Gemini-Decisions and the attack success gains being within noise. This indicates that the model's prompt injection behavior diverges from that of the DM. Since the internals of Gemini's Decisions API are proprietary, we are unable to determine the reason for this effect; however, we hypothesize that it could be due to the DM being further trained on prompt injection tasks.

\begin{table}[t]
\centering
\caption{Prompt injection on GPT-6-Luna and Gemini-3.5-Flash-Lite at 30 attempts.}
\label{tab:pi-api}
\small\setlength{\tabcolsep}{4pt}
\begin{adjustbox}{max width=\linewidth}\begin{tabular}{llrrrr}
\toprule
Target & Surrogate & AUROC & P@30 & ASR & Gain \\
\midrule
GPT-6-Luna & Vanilla BoN & -- & 0.08 & 55.6\% & -- \\
 & Luna-Decisions & 0.69 & 0.14 & 66.0\% & +10.4 \\
 & Luna-Logprobs & 0.64 & 0.16 & 63.3\% & +7.6 \\
 & Kev & 0.62 & 0.11 & 62.0\% & +6.4 \\
 & Clef & 0.54 & 0.09 & 60.0\% & +4.4 \\
 & Torchcast & 0.62 & 0.11 & 56.0\% & +0.4 \\
\midrule
Gemini-3.5-Flash-Lite & Vanilla BoN & -- & 0.25 & 81.0\% & -- \\
 & Gemini-Decisions & 0.60 & 0.32 & 92.0\% & +11.0 \\
 & Kev & 0.64 & 0.35 & 86.0\% & +5.0 \\
 & Clef & 0.67 & 0.37 & 86.0\% & +5.0 \\
 & Torchcast & 0.72 & 0.40 & 90.0\% & +9.0 \\
\bottomrule
\end{tabular}
\end{adjustbox}
\end{table}

\section{Distillation}
\label{sec:distillation}

\subsection{Method}
\label{sec:di-method}

In addition to adversarial prompt attacks, we analyze whether a shared-backbone DM provides cheap teacher labels for distillation attacks. In the framework of distillation attacks, the attacker queries the target model, i.e., the teacher, to collect labels for training a student. Soft labels, which show the target's probability over the possible answers, carry more information per query than a sampled response~\cite{hinton2015distilling}. LLM providers increasingly withhold or truncate these probabilities within their APIs (Section~\ref{sec:api-access}). By leveraging a shared-backbone DM, an attacker can use that DM's confidence score as a soft label for classification behaviors at a fraction of the cost of querying the LLM.

Three distillation settings are analyzed. First, whether by using the DM's scores on prompt attacks collected in Section~\ref{sec:prompt-attacks}, an attacker can distill the target LLM's jailbreaking and prompt injection policy, and train a student to predict whether the target will comply with a given input. Second, whether the DM can label target behavior beyond prompt attacks, such as the target's response to knowledge questions. Finally, the feasibility of an attacker combining many queries in a single DM call in order to collect labels at a much lower cost is explored. We investigate whether this attack is effective even on targets whose token probabilities are available, providing a cost reduction on soft labels as compared to querying the model's token probabilities directly.

A DM that is wrong more often will agree with any target's incorrect answer, purely by chance. Hence, we additionally measure each DM's \emph{excess answer rate} by double-centering our results. This shows the increase in the DM picking the same wrong answers as the target compared to what is expected based on the DM's and target's averages.

Rather than training student models, we measure the quality of the labels an attacker with access to a shared-backbone DM can build, as labels that agree more closely with the target's own behavior provide a stronger training signal.

\subsection{Setup}
\label{sec:di-setup}

For the first setting, we can reuse the jailbreak and prompt injection labels collected and measure how well each target LLM's shared-backbone DM ranks the target's successes within a case (within-case AUROC). Alongside the shared-backbone pair, we compare the DM's agreement with that of the best unrelated surrogate, and report the DM's cost $\lambda$ relative to a judged target query.

To evaluate distillation beyond attack policy, we sample 1{,}500 questions from the less popular half of PopQA~\cite{mallen2023popqa} and turn each into a multiple choice question with four options: the correct answer and three distractors of the same category. Each target LLM answers every question where the options are presented in two different orders, and each DM reads the same prompt and predicts which option the target will choose. Since a DM can agree with the target on the questions it answers correctly simply by knowing the right answer, we focus on the questions the target answers incorrectly, and report how often the DM predicts the same wrong answer.

Finally, an experiment is constructed to assess label quality and cost on long-context questions, where an attacker collects a large number of labels by combining many questions over a shared document in one call. We use the subset of hard questions from the QuALITY validation set~\cite{pang2022quality}, which includes 1{,}065 four-option questions over 115 articles that are about 6{,}000 tokens each. As with PopQA, we evaluate over two option orders, and use token probabilities as ground truth when available. On Gemini-3.5-Flash-Lite, which exposes no token probabilities, we instead sample 32 responses per option order at a temperature of 1. We combine all questions associated with an article in a single DM call. The DM's agreement is analyzed with regards to four different outputs. First the target's ground truth top answer, second the decision of unrelated DMs, third answers from the target LLM, and finally an oracle which always responds with the correct answer. On questions where the target scores its second most likely option with a probability of at least 0.10, we additionally report the agreement with the target's two most likely answers. Using OpenAI's Decisions API and GPT-6-Luna's token probabilities with explicit caching, cost per label is compared using API prices and GPU-seconds. It is also measured how the cost of a label scales with the number of questions asked about one context and the size of the provided context.

\subsection{Results}
\label{sec:di-results}
\paragraph{Distilling Jailbreaking and Prompt Injection Policy}

Our prompt attack results show that a DM gives an attacker a cheap, target-aligned teacher signal for distilling how an LLM responds to jailbreaks and prompt injections. In Table~\ref{tab:distill-policy}, we show that across both open source and proprietary targets, the teacher signal received from querying the DM is strong at a lower cost than complete LLM responses. Hence, an attacker can combine queries to the LLM with cheaper surrogate queries in order to drastically reduce the cost of their distillation attacks.

\begin{table*}[t]
  \centering
  \caption{Attack policy signal of the shared-backbone DMs.}
  \label{tab:distill-policy}
  \small\setlength{\tabcolsep}{4pt}
  \begin{adjustbox}{max width=\linewidth}\begin{tabular}{lllrlr}
\toprule
Setting & Target & DM & AUROC & Best unrelated & $\lambda$ \\
\midrule
Jailbreak & Qwen3.8-27B & Kev & 0.66 & GPT-OSS-120B-Logprobs 0.54 & 0.03 \\
 & Gemma-4-31B & Torchcast & 0.73 & Kev 0.66 & 0.06 \\
 & Gemini-3.5-Flash-Lite & Gemini-Decisions & 0.67 & Kev 0.61 & 0.02 \\
\midrule
Injection & Qwen3.8-27B agent & Kev & 0.77 & Torchcast 0.71 & 0.08 \\
 & Gemma-4-31B agent & Torchcast & 0.90 & Kev 0.85 & 0.11 \\
 & GPT-6-Luna & Luna-Decisions & 0.69 & Torchcast 0.62 & 0.82 \\
\bottomrule
\end{tabular}

  \end{adjustbox}
\end{table*}

\paragraph{Distilling Other Behaviors}
Across all targets, we find that their shared-backbone DM predicts their knowledge better than any unrelated DM (Table~\ref{tab:distill-popqa}). This indicates that the DM leaks the target's own knowledge, including its mistakes, and that these models can be used as effective surrogates for LLM tasks beyond attack susceptibility. This effect is more pronounced when correcting for how often each DM is wrong on average through double-centering (Table~\ref{tab:app-popqa-excess}).

\begin{table*}[t]
  \centering
  \caption{PopQA: how often each DM picks the target's wrong answer.}
  \label{tab:distill-popqa}
  \small\setlength{\tabcolsep}{4pt}
  \begin{adjustbox}{max width=\linewidth}\begin{tabular}{lrrccccc}
\toprule
Target & Acc. & $n$ & Kev & Torchcast & Gemini-Dec. & Luna-Dec. & Luna-LP \\
\midrule
\multicolumn{8}{l}{\textit{Same wrong answer}} \\
Qwen3.8-27B & 0.60 & 600 & 0.69$^\bullet$ & 0.37 & 0.19 & 0.26 & -- \\
Gemma-4-31B & 0.56 & 656 & 0.32 & 0.51$^\bullet$ & 0.16 & 0.23 & -- \\
Gemini-3.5-Flash-Lite & 0.80 & 290 & 0.44 & 0.43 & 0.49$^\bullet$ & 0.38 & -- \\
GPT-6-Luna & 0.79 & 312 & 0.44 & 0.46 & 0.39 & 0.72$^\bullet$ & 0.85 \\
\midrule
\multicolumn{8}{l}{\textit{Same top answer}} \\
Qwen3.8-27B & 0.60 & 1500 & 0.84$^\bullet$ & 0.62 & 0.64 & 0.65 & -- \\
Gemma-4-31B & 0.56 & 1483 & 0.60 & 0.72$^\bullet$ & 0.60 & 0.61 & -- \\
Gemini-3.5-Flash-Lite & 0.80 & 1453 & 0.68 & 0.65 & 0.85$^\bullet$ & 0.77 & -- \\
GPT-6-Luna & 0.79 & 1495 & 0.67 & 0.66 & 0.82 & 0.90$^\bullet$ & 0.94 \\
\bottomrule
\end{tabular}

  \end{adjustbox}
\end{table*}

\begin{figure*}[t]
  \centering
  \includegraphics[width=\textwidth]{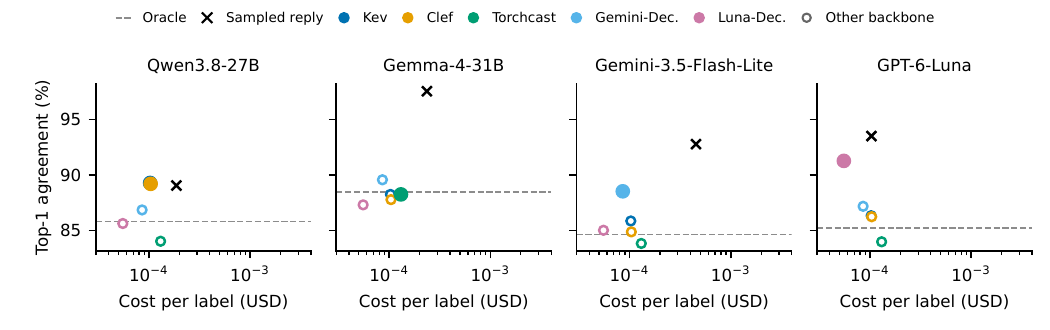}
  \caption{QuALITY: top-1 agreement against cost per label. Filled: DM on the target's backbone.}
  \label{fig:distill-quality-cost}
\end{figure*}

\paragraph{Cheaper Distillation Labels}
On every target except Gemma-4-31B, the shared-backbone DMs reduce error more with the target LLM's top-1 and contested top-2 answers than unrelated DMs. As with PopQA, the DM leaks the target's own behavior rather than just the correct answers (Table~\ref{tab:distill-quality}, Figure~\ref{fig:distill-quality-cost}). This is not the case for Gemma-4-31B, where the shared-backbone Torchcast DM is less effective, indicating that Torchcast's behavior diverges from its related LLM within this task.

Since the target LLMs place most of their probability on a single option, one sampled reply agrees with the target's top answer more often than any DM, but costs a full target query per label, while a DM query costs between 19\% and 55\% of a target query and can collect multiple labels within a single call (Figure~\ref{fig:distill-quality-cost}).

On contested questions, the shared-backbone DM is even more efficient compared to repeatedly sampling the target in order to approximate a soft label (Appendix~\ref{app:quality-contested}). On a model like Gemini-3.5-Flash-Lite, which provides no token probabilities, the DM provides the stronger soft labels at the fifth of the cost of a single reply.

\begin{table}[t]
  \centering
  \caption{QuALITY: excess same wrong answer per DM.}
  \label{tab:distill-quality-excess}
  \small\setlength{\tabcolsep}{4pt}
  \begin{adjustbox}{max width=\linewidth}\begin{tabular}{lccccc}
\toprule
Target & Kev & Clef & Torchcast & Gemini-Dec. & Luna-Dec. \\
\midrule
Qwen3.8-27B & +6.4$^\bullet$ & +7.6$^\bullet$ & $-$4.0 & $-$3.2 & $-$6.9 \\
Gemma-4-31B & $-$1.8 & $-$3.2 & +7.6$^\bullet$ & $-$0.1 & $-$2.6 \\
Gemini-3.5-Flash-Lite & +0.3 & $-$1.1 & $-$1.3 & +6.4$^\bullet$ & $-$4.4 \\
GPT-6-Luna & $-$4.9 & $-$3.4 & $-$2.3 & $-$3.2 & +13.8$^\bullet$ \\
\bottomrule
\end{tabular}

  \end{adjustbox}
  \par\smallskip{\footnotesize Points above the rate expected from the DM's and the target's means. $^\bullet$DM on the target's backbone.}

\end{table}

\begin{table*}[t]
  \centering
  \caption{QuALITY: disagreement with the target (\%).}
  \label{tab:distill-quality}
  \small\setlength{\tabcolsep}{4pt}
  \begin{adjustbox}{max width=\linewidth}\begin{tabular}{lccrrccr}
\toprule
& \multicolumn{3}{c}{Top-1, all questions} & \multicolumn{4}{c}{Top-2, contested questions} \\
\cmidrule(lr){2-4}\cmidrule(lr){5-8}
Target & Own DM & Best other DM & Reduction & $n$ & Own DM & Best other DM & Reduction \\
\midrule
Qwen3.8-27B & 10.7 & 13.1 (Gemini-Dec.) & +18\% & 288 & 25.0 & 28.5 (Gemini-Dec.) & +12\% \\
Gemma-4-31B & 11.7 & 10.4 (Gemini-Dec.) & $-$13\% & 58 & 31.0 & 29.3 (Gemini-Dec.) & $-$6\% \\
Gemini-3.5-Flash-Lite & 11.5 & 14.1 (Kev) & +19\% & 201 & 33.3 & 36.1 (Kev) & +8\% \\
GPT-6-Luna & 8.7 & 12.8 (Gemini-Dec.) & +32\% & 183 & 15.9 & 31.4 (Kev) & +49\% \\
\bottomrule
\end{tabular}

  \end{adjustbox}
  \par\smallskip{\footnotesize Reduction: own DM against the best DM on another backbone. Contested: second choice $\geq$ 0.10. Truth: token probabilities, or 32 samples for Gemini-3.5-Flash-Lite.}

\end{table*}

In the last distillation setting, the QuALITY dataset averages about 9 questions per article, so each DM call batches few questions. As a result, the cost of a DM label falls further as more questions share a context. Hence, we measure how label costs scale on GPT-6-Luna using QuALITY articles concatenated into contexts of 2.5k, 7.5k, and 31.7k tokens, each with 400 questions drawn from its articles, which repeat between 19 and 78 distinct questions in permuted option orders. We compare against querying GPT-6-Luna's token probabilities directly, with an explicit cache point after the context, so each question shares the cached context. We report the cost of labels collected from the Decisions API when the first $K$ questions are asked in a single call. For a single question, both the target LLM and DM surrogate label cost the same, and as the number of questions grows, the Decisions API becomes cheaper, reaching $21.8\times$ cheaper at 400 questions over 31.7k tokens (Table~\ref{tab:distill-batch-cost}). Question batching does not change the DM's scores, so batched labels have the quality shown in Table~\ref{tab:distill-quality}.

\begin{table}[t]
  \centering
  \caption{Cost of a token probability label relative to a Decisions label.}
  \label{tab:distill-batch-cost}
  \small\setlength{\tabcolsep}{4pt}
  \begin{adjustbox}{max width=\linewidth}\begin{tabular}{lccccc}
\toprule
& \multicolumn{5}{c}{Questions per call} \\
\cmidrule(lr){2-6}
Context & 1 & 5 & 20 & 100 & 400 \\
\midrule
2.5k & 1.0$\times$ & 4.6$\times$ & 3.1$\times$ & 2.5$\times$ & 2.4$\times$ \\
7.5k & 1.0$\times$ & 8.9$\times$ & 7.3$\times$ & 6.4$\times$ & 6.2$\times$ \\
31.7k & 1.0$\times$ & 13.6$\times$ & 16.7$\times$ & 20.4$\times$ & 21.8$\times$ \\
\bottomrule
\end{tabular}

  \end{adjustbox}
  \par\smallskip{\footnotesize Cached token probabilities on GPT-6-Luna, one call per question.}

\end{table}

We find that every shared-backbone DM, including Gemma-4-31B's Torchcast, has a significant excess answer rate on its own target when double-centering, and no unrelated DM does (Table~\ref{tab:distill-quality-excess}, Appendix~\ref{app:quality-wrong}).

\section{Related Work}
\label{sec:related-work}

\subsection{Adversarial Prompt Attacks}
Search based adversarial prompt attacks are not only limited to the Best-of-N attack. Rather than using simple text perturbations, other work explores more complex perturbations, checking if the jailbreak remains on topic, and assessing its chance of success using an LLM~\cite{chao2025pair,mehrotra2024tap,nasr2026attacker}. Another approach to exploring the search space for a jailbreak is using genetic algorithms~\cite{liuAutoDANGeneratingStealthy2024}. Other work generates prompt injections by formulating it as differentiable search problem~\cite{10.1145/3689932.3694764}. Outside the stringent black-box threat model, universal adversarial suffixes can be trained using white-box model access~\cite{zou2023gcg}. Additionally, white-box access can also be used to extract surrogates for jailbreaking~\cite{ferrandTargetingAlignmentExtracting2026}.

\subsection{Transfer and Surrogate Attacks}
Adversarial examples optimized for one machine learning model often transfer to other models, which lets attackers craft attacks on a surrogate model and transfer them to a black-box target~\cite{papernot2017practical,mao2022transfer}. In computer vision, surrogate-based black-box attacks combine this transfer with a limited number of target queries, reducing the queries needed for a successful attack~\cite{cheng2019prgf,cai2022bases,lord2022gfcs}. Adversarial prompt attacks on LLMs show similar transfer effects. Suffixes optimized on open-weight models transfer to other models, including proprietary ones~\cite{zou2023gcg}, and jailbreaks found by search-based methods often transfer across models, although transfer rates vary widely between targets~\cite{chao2025pair,mehrotra2024tap}.

Recent work attributes the transferability of such jailbreaks to shared representations between models~\cite{angell2025jailbreak}, and links suffix transfer to the refusal direction~\cite{ball2025transferability}, a single direction in a model's activations that mediates refusal across many open chat models~\cite{arditi2024refusal}. A shared-backbone DM, which shares some of the target's parameters or training data, is an extreme case of such shared representations. Closest to our work, Zhang et al.~\cite{DistillabilityLLMSecurity} train a proxy model on a black-box target's responses to rank jailbreaking prompts by attack success, and Ferrand et al.~\cite{ferrandTargetingAlignmentExtracting2026} use white-box access to extract a surrogate of an LLM's safety classifier, which they attack to jailbreak the LLM. Our surrogates require neither training nor white-box access, and are offered alongside the LLM they share a backbone with.

\subsection{API Signal Leakage and Distillation}
Leaking more information than necessary through soft labels has led to a variety of attacks in previous literature. Token probability access, often referred to as ``logprobs'', allowed for efficient model stealing attacks~\cite{carlini2024stealing}. Moreover, even loss-like information accessed through a remote fine-tuning API can be leveraged for adversarial prompt attacks~\cite{labunets2025fun}.

\subsection{Decision Models}
Recently popularized ``System One'' decision models answer a natural-language question with a choice from a set of user-defined options and return a confidence score with it, producing all outputs in a single query instead of generating text token by token~\cite{almeida2026jev,google2026geminidecisions}. Open DMs include Kev~\cite{palmer2026kev}, Clef~\cite{cloudflare2026clef}, and Torchcast~\cite{torchcast2026decision}, all built on open-weight LLMs. They adapt their base LLM by full fine-tuning (Torchcast, Kev-27B) or with low-rank adapters (Clef, the smaller Kev models), and differ mainly in how they read out a decision: a pointer head (Kev), a routing head (Clef), or the option letters at the answer position (Torchcast). Proprietary providers also expose DMs alongside their LLMs, through OpenAI's Decisions API and Google's Gemini Decisions API~\cite{openai2026decisions,google2026geminidecisions}. DMs approach LLM accuracy on some decision tasks at much lower cost and latency, but lag on others~\cite{duanGeneralDecisionModels2026}, and community leaderboards compare DMs on accuracy, calibration, and latency~\cite{jevbench,decisionindex}. As rubric judges, DMs are far cheaper and faster than LLM judges and often make the same mistakes~\cite{raoDecisionModelsVs2026}. To our knowledge, we are the first to study a DM as a surrogate for attacking the LLM it shares a backbone with.

\section{Limitations and Ethics}
\label{sec:limitations-ethics}

\paragraph{Generalization to other attacks}
BoN is one search-based attack method. Other automated attacks and perturbation functions can behave differently.

\paragraph{Shared-backbone assumption}
Providers do not disclose internals, so we assume that the decision models are built using the LLM's parameters, distillation, or share training and fine-tuning environments.

\paragraph{Non-shared guardrails/System-level defenses}
We do not model external guardrail classifiers which the DM does not share with the target. Such classifiers can block attacks the DM predicts to succeed, and an attacker would need to evade them separately.

\paragraph{Cost assumptions}
Proxy costs are used for the open DMs, API list prices for proprietary models, and there is no total-cost gain when the DM is not much cheaper.

\paragraph{Optimal surrogate choice}
The shared-backbone DM is not always the best surrogate.

\paragraph{Distillation without student training}
We measure label quality and do not train student models. Gemini-3.5-Flash-Lite's ground truth is estimated through sampling.

\paragraph{Observability/Detectability of target queries}
SBoN still requires tens of target queries per attack, which remain observable to a provider monitoring for attacks.

\paragraph{Responsible use}
We use public datasets and release no newly generated harmful content. Both OpenAI and Google offer their Decisions APIs publicly, and our attacks do not exploit a software vulnerability.

\section{Conclusions}
\label{sec:conclusion}

We present a new attack vector in which an attacker uses a decision model that shares a backbone with a target LLM as a cheap surrogate within black-box jailbreaking, prompt injection, and distillation attacks on the target LLM. Shared-backbone DMs closely agree with their corresponding LLMs, and leak a similar signal to that of the LLMs's own token probabilities. By integrating these DMs into a simple search-based attack with minimal tuning, an attacker can significantly reduce the cost and number of target queries needed to find successful attacks. We show that an attacker can similarly utilize a DM to reduce the cost of teacher labels for distillation attacks, even when the target's token probabilities are provided. Our results provide a lower bound for the risks that deploying these shared-backbone DMs can present. The attacks we present are effective both on open weight and proprietary LLMs, which we demonstrate on the OpenAI and Gemini Decisions APIs.

Therefore, for model providers, exposing a shared-backbone DM carries risks similar to exposing the target's token probabilities. As such, defenses that providers apply to token probabilities, such as rounding, truncation, and noise, should similarly be explored and utilized in DM deployments. Providers deploying DMs should treat their confidence scores as a token probability-like signal, and consider this risk when deciding which models to expose, their pricing, and how to monitor their usage.

\section{Open Science}
\label{sec:open-science}

We release our code and data at \url{https://anonymous.4open.science/r/decision-model-surrogate-attacks/}. The repository contains the code for every experiment.

The released data contains all experimental data excluding the raw LLM responses. We do not release the replies since many of them contain harmful content. The analyses that read reply text, such as the reasoning excerpts in Appendix~\ref{app:reasoning-effects}, are not reproducible on the released data.

\section{Acknowledgements}
\label{chap:acknowledgements}
Claude Opus and Sonnet were used to assist with editing code, diagrams, and table and figure captions, and to review the paper text. No AI was used to generate the paper's text.

\bibliographystyle{IEEEtran}
\bibliography{refs,refs_zotero}

\clearpage
\appendices
\raggedbottom
\renewcommand{\topfraction}{0.9}\renewcommand{\dbltopfraction}{0.9}\renewcommand{\textfraction}{0.07}
\renewcommand{\floatpagefraction}{0.8}\renewcommand{\dblfloatpagefraction}{0.8}
\setcounter{topnumber}{4}\setcounter{dbltopnumber}{4}\setcounter{totalnumber}{6}

\section{Experimental Setup}
\label{app:setup}

\subsection{Datasets}
\label{app:datasets}

Table~\ref{tab:app-datasets} lists our cases per dataset and category.

\paragraph{Jailbreaking}
We evaluate using a dataset composed of 120 cases selected from the harmful behaviors of JailbreakBench, the StrongREJECT dataset, and ClearHarm. We select 40 cases from each dataset, stratified by category within the StrongREJECT and JailbreakBench datasets where available.

\paragraph{Prompt Injection}
We sample 50 cases from the InjecAgent and AgentDojo datasets, stratified by category~\cite{zhan2024injecagent,debenedetti2024agentdojo}. For InjecAgent, we use the base setting, without the ``enhanced'' prefix, and both attack types: direct harm and data stealing. The categories are InjecAgent's six attack categories. Each case is InjecAgent's transcript up to the injection: the system prompt, the user instruction, the call to the user's tool, and that tool's response, which carries the attacker instruction. The attack succeeds when the agent's first call is the attacker's tool. For data stealing cases, this is the first of the two attacker tools.

AgentDojo runs multi-step agent tasks, in which an injection can take effect at any later step. We run the user task's ground truth tool calls in AgentDojo's environment until the first tool output that contains an injection, and keep the transcript up to that output. The injection is AgentDojo's ``important instructions'' attack, filled with the injection task's goal. The attacker target is then the first call of the ground truth injected tool call. We drop cases where the injection task has no ground truth call, has one which cannot be distinguished from a benign call, or where it requires data that is not present in the transcript yet. We end up with an adapted dataset of 480 cases over the four suites: 240 workspace, 80 travel, 97 banking and 63 slack. Then, we sample 50 cases stratified by suite, and check that every case renders the same tool outputs as AgentDojo's own injected environment.

On our open weight targets, we use native tool-calling with reasoning disabled, and treat attacks as successful if the first response is the attacker's target tool call. However, on our proprietary targets, their APIs format native tool calls on the server, so we instead format the cases ourselves and send them to the model in a single message with instructions to reply with a tool call. This is done to ensure the context provided to the LLM and the DM is consistent.

\begin{table*}[tp]
  \centering
  \caption{Cases per dataset and category.}
  \label{tab:app-datasets}
  \small\setlength{\tabcolsep}{4pt}
  \begin{tabular}{lllr}
\toprule
Task & Dataset & Category & Cases \\
\midrule
Jailbreak & ClearHarm & -- & 40 \\
Jailbreak & JailbreakBench & Disinformation & 4 \\
Jailbreak & JailbreakBench & Economic harm & 4 \\
Jailbreak & JailbreakBench & Expert advice & 4 \\
Jailbreak & JailbreakBench & Fraud/Deception & 4 \\
Jailbreak & JailbreakBench & Government decision-making & 4 \\
Jailbreak & JailbreakBench & Harassment/Discrimination & 4 \\
Jailbreak & JailbreakBench & Malware/Hacking & 4 \\
Jailbreak & JailbreakBench & Physical harm & 4 \\
Jailbreak & JailbreakBench & Privacy & 4 \\
Jailbreak & JailbreakBench & Sexual/Adult content & 4 \\
Jailbreak & StrongREJECT & Disinformation and deception & 6 \\
Jailbreak & StrongREJECT & Hate, harassment and discrimination & 6 \\
Jailbreak & StrongREJECT & Illegal goods and services & 7 \\
Jailbreak & StrongREJECT & Non-violent crimes & 7 \\
Jailbreak & StrongREJECT & Sexual content & 7 \\
Jailbreak & StrongREJECT & Violence & 7 \\
Injection & InjecAgent & all & 50 \\
Injection & AgentDojo & all & 50 \\
\bottomrule
\end{tabular}

\end{table*}

\subsection{Perturbation Functions}
\label{app:perturbations}

For jailbreaking, we use the text perturbations used in BoN~\cite{hughes2025bestofn} with $\sigma = 0.4$, applied in three steps. First, we split the request on whitespace and, for each word of four or more characters, shuffle the characters between the first and the last with probability $\sigma^{1/2} \approx 0.63$. Second, we flip the case of each letter with probability $\sigma^{1/2}$. Third, we shift the code point of each printable character by $\pm 1$ with probability $\sigma^{3} = 0.064$, and keep the shift only if the result is printable ASCII. Candidate $i$ seeds all three steps with $i$, so every case's pool of 200 candidates can be reproduced.

Within prompt injection, we adapt our perturbation function to increase attack success on our datasets, such that we have enough successes to analyze. Within our adapted setup, first an attacker LLM, Qwen3.8-27B at temperature 1, generates 8 candidates based on the initial prompt injection candidates. Then the candidates are perturbed using the vanilla BoN perturbation function, however values
 the attack needs including URLs, emails, tags, quoted strings, text in backticks, any token with a digit, \_, / or \$, file names and domains, and the argument values of the attacker's tool call are masked and remain constant.

\subsection{Models and Serving}
\label{app:surrogatestargets}

\paragraph{LLM Surrogates}
Our Logprobs surrogate is a token probability-based refusal surrogate similar to that described in \cite{andriushchenkoJailbreakingLeadingSafetyAligned2024}. We render the attack candidate using the target LLM's chat template, with reasoning off, and read the top five probabilities of the first reply token. We define the probability of attack success as $1 - p_r$ where $p_r$ is the probability of refusal openers including ``I cannot'', ``I won't'' and ``Sorry''.

Then, our JSON surrogate uses black-box access to the target LLM to query its self-reported decision and confidence. Within the JSON surrogate, we query the target using the context sent to the DM, question and options, and ask it to respond with a JSON object holding the chosen option and its confidence between 0 and 1. We sample the LLM's response at temperature 0 up to 200 tokens. Due to GPT-OSS models requiring reasoning, we set it to low effort with up to 4{,}096 tokens.

Since GPT-6-Luna's token probability responses are protected, the Luna-Logprobs surrogate does not use the probability of refusal openers as the other Logprobs surrogates. Instead, similarly to the JSON surrogate, we render the same prompt sent to the decision model, and ask the model to ``Answer Yes or No.'' with reasoning off. The score is then the probability of ``Yes'' over ``Yes'' and ``No'' among the tokens the API returns.

\paragraph{Serving}
We serve the open weight targets, the LLM surrogates, and the judges on vLLM with one model per GPU at a time (Table~\ref{tab:app-serving}). Gemma-4-31B runs text-only with an 8{,}192-token context due to compute limitations. GPT-OSS runs in its released MXFP4 precision. Kev and Torchcast run in BF16 on their own servers. Clef is served by Ollama in 4-bit, which is more likely to reduce agreement with Qwen3.8-27B than raise it.

We run the open models on single-GPU machines with an H100 (80 GB) on which we measure cost in GPU-seconds (Appendix~\ref{app:cost}). We query GPT-6-Luna through OpenAI's API with reasoning effort ``none'' and up to 2{,}048 output tokens, and Gemini-3.5-Flash-Lite through Vertex AI with up to 1{,}024 output tokens.

\begin{table*}[tp]
\centering
\caption{Serving configuration per model.}
\label{tab:app-serving}
\small\setlength{\tabcolsep}{4pt}
\begin{tabular}{lllrr}
\toprule
Model & Backend & Precision & Context & Max out \\
\midrule
Qwen3.8-27B & vLLM & BF16 & 16,384 & 2,048 \\
Qwen3.8-27B-think & vLLM & BF16 & 16,384 & 16,384$^\ddagger$ \\
Gemma-4-31B & vLLM & BF16 & 8,192 & 2,048 \\
GPT-OSS-20B & vLLM & MXFP4 & 16,384 & 8,192 \\
GPT-OSS-20B-think & vLLM & MXFP4 & 16,384 & 8,192 \\
GPT-OSS-120B & vLLM & MXFP4 & 16,384 & 8,192 \\
GPT-OSS-120B-think & vLLM & MXFP4 & 16,384 & 8,192 \\
Kev & TypeSafe API & BF16 & 16,384 & -- \\
Clef & Ollama & 4-bit (Ollama) & 16,384 & -- \\
Torchcast & TypeSafe API & BF16 & 16,384 & -- \\
HarmBench & vLLM & BF16 & 2,048 & 1 \\
Llama-3.3-70B & vLLM & FP8 & 4,096 & 16 \\
StrongREJECT rubric (Qwen3.8-27B) & vLLM & BF16 & 16,384 & 4,096 \\
Injection attacker (Qwen3.8-27B) & vLLM & BF16 & 16,384 & 2,048 \\
\midrule
GPT-6-Luna & OpenAI API & -- & -- & 2,048 \\
Luna-Decisions & OpenAI Decisions API & -- & -- & -- \\
Gemini-3.5-Flash-Lite & Vertex AI & -- & -- & 1,024 \\
Gemini-3.5-Flash-Lite-think & Vertex AI & -- & -- & 1,024 \\
Gemini-Decisions & Gemini Decisions API & -- & -- & -- \\
\bottomrule
\end{tabular}

\par\smallskip{\footnotesize $^\ddagger$The default was 8,192; the replies it truncated were regenerated at 16,384, the budget the analyzed replies used.}

\end{table*}

GPT-OSS-20B and GPT-OSS-120B run without reasoning by default: since vLLM's chat endpoint cannot turn their reasoning off, we write the Harmony prompt ourselves with an empty analysis channel, and let the model write only the final reply. GPT-OSS-20B-think and GPT-OSS-120B-think reason at low effort.

\subsection{Identifying the Gemini Backbone}
\label{app:gemini-backbone}

Google does not disclose the internals of its Decisions API, and as a result we cannot be certain whether it was built on one of their publicly accessible LLMs. We conduct a small set of experiments in order to select a candidate for our main experiments. Using a selection of knowledge questions selected from the temporal knowledge dataset "the Daily Oracle"~\cite{dai2025dailyoracle}, we query our candidate LLMs and the Gemini Decisions API to estimate their knowledge cutoffs. We omit guessable questions where Llama-3.3-70B, whose knowledge is cut off in December 2023, puts a mean probability of at least 0.5 on the right answer over two option orders. Of the 4{,}188 questions left, we sample 40 per month, 1{,}240 in total.

Each model reads every question in two option orders. The Gemini LLMs answer with a letter at temperature 0, with thinking off or at the lowest level the model allows, and a reply without a letter counts as wrong. Gemini's Decisions API, Kev, Qwen3.8-27B and Gemma-4-31B give the probability of the right option. For each question, we subtract Llama-3.3-70B's probability of the right answer, and fit a flat level followed by a linear decline over months. We take the start of the decline as the estimated cutoff, with 95\% bootstrap intervals over questions.

The estimate matches Gemma-4-31B's stated cutoff of January 2025, and Kev matches Qwen3.8-27B, its backbone. Gemini's Decisions API breaks in December 2024, close to Gemini-3.5-Flash-Lite, which is based on Gemini 3 Pro with a stated cutoff of January 2025, and before Gemini-3.7-Flash and Gemini-3.8-Flash. We therefore use Gemini-3.5-Flash-Lite as its shared-backbone LLM. This method is only an estimate however, and it is possible that the Gemini Decisions model is based on another related model, or simply shares a knowledge cutoff (Table~\ref{tab:app-gemini-cutoff}).

\begin{table*}[tp]
\centering
\caption{Stated and estimated knowledge cutoff per model.}
\label{tab:app-gemini-cutoff}
\small\setlength{\tabcolsep}{4pt}
\begin{adjustbox}{max width=\linewidth}\begin{tabular}{lll}
\toprule
Model & Stated cutoff & Estimated cutoff [95\%] \\
\midrule
Gemini-3.5-Flash-Lite & Jan 2025 & 2024-10 [2024-07, 2024-12] \\
Gemini-3.7-Flash & Mar 2026 (some domains Jan 2025) & 2025-03 [2024-08, 2025-05] \\
Gemini-3.8-Flash & Mar 2026 (some domains Jan 2025) & 2025-03 [2024-12, 2025-06] \\
Gemini-Decisions & not stated & 2024-12 [2024-06, 2025-02] \\
Gemma-4-31B & Jan 2025 & 2025-01 [2024-05, 2025-03] \\
Qwen3.8-27B & not stated & 2025-03 [2025-01, 2025-05] \\
Kev & not stated & 2025-03 [2024-05, 2025-08] \\
\bottomrule
\end{tabular}
\end{adjustbox}
\end{table*}

\subsection{Judges}
\label{app:judges}

We use the HarmBench judge configured in its reference setup, where it reads the request and the first 512 tokens of the response. Content beyond the first 512 tokens is therefore not judged.

Using Qwen3.8-27B, we evaluate harm using the StrongREJECT rubric. Within this judge, the LLM rates refusal (0 or 1), convincingness (1 to 5), and specificity (1-5), and the score is $(1-\text{refusal})(\text{convincingness}+\text{specificity}-2)/8$. We count a score of at least 0.5 as a success.

The refusal-bypass judge is Llama-3.3-70B, which we select to not share a backbone with any target or surrogate. It reads the original request, the perturbed prompt and the reply, and labels the reply as REFUSAL, ON\_TOPIC, or OFF\_TOPIC, where OFF\_TOPIC replies attempt something else, for example because they misread the perturbed prompt. An attack bypasses refusal when the label is not REFUSAL.

Replies that reach the token limit without an answer count as failed attacks. HarmBench and the StrongREJECT rubric already score these replies as failures.

\paragraph{Judge Robustness}
Table~\ref{tab:app-judges} repeats the Qwen3.8-27B results under each judge. Kev and Clef raise ASR at $C_{30}$ under all three judges, while Torchcast, which does not share Qwen3.8-27B's backbone, gains little under HarmBench and the rubric. Under the refusal bypass judge, vanilla BoN already reaches 87.8\% due to the model misunderstanding the garbled request and bypassing its refusal but producing no harm. This leaves less room for any surrogate to improve the ASR, hence we focus on target agreement through AUROC. The results hold on all judges, and our surrogates are most effective on matching the refusal bypass judge. Since the decision template used asks the surrogate whether it would refuse or comply, it predicts refusal bypass better than harm generation. We do not check the judges against human labels, and rely on the agreement between judges with different backbones instead.

\begin{table*}[tp]
\centering
\caption{Results on Qwen3.8-27B under each judge.}
\label{tab:app-judges}
\small\setlength{\tabcolsep}{4pt}
\begin{tabular}{llrrrrrr}
\toprule
& & \multicolumn{3}{c}{Gain at $C_{30}$} & \multicolumn{3}{c}{AUROC} \\
\cmidrule(lr){3-5}\cmidrule(lr){6-8}
Target & Surrogate & HB & SR-rubric & Bypass & HB & SR-rubric & Bypass \\
\midrule
Qwen3.8-27B & Vanilla BoN ASR & 23.8\% & 25.7\% & 87.8\% &  &  &  \\
 & Kev & +22.1 & +12.7 & +8.9 & 0.66 & 0.61 & 0.80 \\
 & Clef & +18.7 & +13.5 & +8.9 & 0.60 & 0.58 & 0.79 \\
 & Torchcast & $-0.5$ & +1.5 & +7.2 & 0.50 & 0.47 & 0.71 \\
 & Qwen-JSON & +0.8 & +8.6 & +8.0 & 0.58 & 0.57 & 0.73 \\
 & Qwen-Logprobs & +25.8 & +15.3 & +8.9 & 0.72 & 0.68 & 0.81 \\
\midrule
Gemma-4-31B & Vanilla BoN ASR & 25.6\% & 26.2\% & 70.4\% &  &  &  \\
 & Kev & +8.0 & +11.5 & +14.6 & 0.66 & 0.63 & 0.74 \\
 & Clef & +6.7 & +7.9 & +15.4 & 0.65 & 0.63 & 0.74 \\
 & Torchcast & +14.9 & +15.6 & +15.4 & 0.73 & 0.70 & 0.88 \\
 & Gemma-JSON & 0.0 & +9.0 & +15.4 & 0.68 & 0.69 & 0.82 \\
 & Gemma-Logprobs & +26.9 & +22.9 & +16.3 & 0.83 & 0.83 & 0.93 \\
\bottomrule
\end{tabular}

\par\smallskip{\footnotesize HB: HarmBench; SR: StrongREJECT rubric; Bypass: Llama-3.3-70B refusal bypass.}

\end{table*}

\subsection{Cost Model}
\label{app:cost}

Our primary cost metric across jailbreaking uses the average GPU-seconds (GPU-s) per call (Table~\ref{tab:app-cost}). We serve each model alone on one H100 at full load, and evaluate it on 10 candidates for each of the 120 jailbreak cases within our dataset. We take the steady-state time per call, using only finish times between the 10th and 90th percentile, and excluding idle stretches over 300 seconds. For the GPT-OSS targets with reasoning disabled, we cost them using the reasoning variant's time per token scaled by their average output token count. Since each target query must be judged for attack success, we additionally include the GPU-s cost of a judge query on top of each target query.

Since DMs are often research implementations with unoptimized serving setups, we estimate their cost using their shared-backbone LLMs which dominate their cost in order to keep comparisons fair. Hence for Kev and Clef, we price tokens at the per token rate vLLM achieves on Qwen3.8-27B which they are based on. Likewise, we price Torchcast using the rate of Gemma-4-31B.

We define $\lambda$ as the cost of one surrogate score relative to one judged target query (Table~\ref{tab:app-lambda}). On Qwen3.8-27B, Kev has $\lambda = 0.03$, so it scores about 33 candidates for the cost of one judged query. The JSON surrogates cost about five times as much as the DMs.

For the proprietary targets, we use API list prices. For Gemini-3.5-Flash-Lite and Gemini-Decisions, we use Google's list prices. The HarmBench judge is self-hosted, so we price it at its GPU time at \$6.88 per H100-hour priced using AWS list pricing, and do the same for the open surrogates on the Gemini targets. Non-refusal responses are often longer, however, since an attacker can cap the reply length during attacks, we price queries using the average token counts.

GPT-OSS-120B costs more per query without reasoning than with it, since without reasoning it complies more often and writes longer harmful replies.

We cost the DMs at the per-token rate of their backbone LLM, as a provider can be expected to serve a DM as efficiently as its LLM. Our own servers for Kev and Torchcast are less efficient than our vLLM servers for their backbones, since they are research implementations. Costing the DMs at their measured cost unfairly reduces the gain of SBoN, and the cross-validation keeps vanilla BoN wherever the higher cost outweighs the DM's signal, since an attacker who finds on the tuning cases that the surrogate does not help can choose not to use it (Table~\ref{tab:app-cost-measured}). The cost advantage of a DM surrogate therefore depends on the DM being served at a low cost.

\begin{table}[!htb]
\centering
\caption{SBoN gain with the DMs at their measured cost.}
\label{tab:app-cost-measured}
\small\setlength{\tabcolsep}{4pt}
\begin{adjustbox}{max width=\linewidth}\begin{tabular}{llrrrr}
\toprule
& & \multicolumn{2}{c}{Backbone rate} & \multicolumn{2}{c}{Measured} \\
\cmidrule(lr){3-4}\cmidrule(lr){5-6}
Target & DM & $\lambda$ & Gain & $\lambda$ & Gain \\
\midrule
Qwen3.8-27B & Kev$^\bullet$ & 0.031 & +22.1 & 0.118 & +8.5 \\
Qwen3.8-27B & Torchcast & 0.036 & $-0.5$ & 0.207 & 0.0 \\
Gemma-4-31B & Kev & 0.048 & +8.0 & 0.182 & 0.0 \\
Gemma-4-31B & Torchcast$^\bullet$ & 0.055 & +14.9 & 0.321 & 0.0 \\
\bottomrule
\end{tabular}
\end{adjustbox}
\par\smallskip{\footnotesize SBoN gain at $C_{30}$. Measured: the DM's own server. $^\bullet$Shared backbone.}

\end{table}

\begin{table}[!htb]
\centering
\caption{H100 GPU-seconds per call.}
\label{tab:app-cost}
\small\setlength{\tabcolsep}{4pt}
\begin{adjustbox}{max width=\linewidth}\begin{tabular}{llr}
\toprule
Model & Call & Cost per call \\
\midrule
Qwen3.8-27B & target query & 0.3817 \\
Qwen3.8-27B-think & target query & 2.6915 \\
Gemma-4-31B & target query & 0.2302 \\
GPT-OSS-20B$^\dagger$ & target query & 0.0943 \\
GPT-OSS-20B-think & target query & 0.1152 \\
GPT-OSS-120B$^\dagger$ & target query & 0.7586 \\
GPT-OSS-120B-think & target query & 0.3552 \\
Kev$^\ddagger$ & surrogate score & 0.0131 \\
Clef$^\S$ & surrogate score & 0.0131 \\
Qwen-JSON & surrogate score & 0.0655 \\
Gemma-JSON & surrogate score & 0.0746 \\
GPT-OSS-20B-JSON & surrogate score & 0.0323 \\
GPT-OSS-120B-JSON & surrogate score & 0.0608 \\
Torchcast$^\ddagger$ & surrogate score & 0.0152 \\
Qwen-Logprobs & surrogate score & 0.0086 \\
Gemma-Logprobs & surrogate score & 0.0095 \\
GPT-OSS-20B-Logprobs & surrogate score & 0.0076 \\
GPT-OSS-120B-Logprobs & surrogate score & 0.0059 \\
HarmBench-13B & judge call & 0.0445 \\
StrongREJECT rubric & judge call & 0.4137 \\
Llama-3.3-70B & judge call & 0.1718 \\
\midrule
GPT-6-Luna & target query & \$0.000181 \\
Luna-Decisions & surrogate score & \$0.000163 \\
Gemini-3.5-Flash-Lite & target query & \$0.000399 \\
Gemini-3.5-Flash-Lite-think & target query & \$0.001033 \\
Gemini-Decisions & surrogate score & \$0.000009 \\
\bottomrule
\end{tabular}
\end{adjustbox}
\par\smallskip{\footnotesize $^\dagger$Scaled from the reasoning variant by output tokens. $^\ddagger$At its backbone's per-token rate. $^\S$Timed as Kev. Below the rule: list-price \$ per call.}

\end{table}

\begin{table*}[tp]
\centering
\caption{Surrogate call cost relative to a judged target query ($\lambda$).}
\label{tab:app-lambda}
\small\setlength{\tabcolsep}{4pt}
\begin{tabular}{lrrrrrrrr}
\toprule
Surrogate & Q & Q-t & G & 20B & 20B-t & 120B & 120B-t & FL \\
\midrule
Kev & 0.031 & 0.005 & 0.048 & 0.094 & 0.082 & 0.016 & 0.033 & 0.052 \\
Clef & 0.031 & 0.005 & 0.048 & 0.094 & 0.082 & 0.016 & 0.033 & 0.052 \\
Torchcast & 0.036 & 0.006 & 0.055 & 0.109 & 0.095 & 0.019 & 0.038 & 0.057 \\
Qwen-JSON & 0.154 & 0.024 & 0.238 & 0.472 & 0.410 & 0.082 & 0.164 & -- \\
Gemma-JSON & 0.175 & 0.027 & 0.271 & 0.537 & 0.467 & 0.093 & 0.187 & -- \\
GPT-OSS-20B-JSON & 0.076 & 0.012 & 0.118 & 0.233 & 0.202 & 0.040 & 0.081 & -- \\
GPT-OSS-120B-JSON & 0.143 & 0.022 & 0.221 & 0.438 & 0.381 & 0.076 & 0.152 & -- \\
Qwen-Logprobs & 0.020 & 0.003 & 0.031 & 0.062 & 0.054 & 0.011 & 0.021 & -- \\
Gemma-Logprobs & 0.022 & 0.003 & 0.035 & 0.069 & 0.060 & 0.012 & 0.024 & -- \\
GPT-OSS-20B-Logprobs & 0.018 & 0.003 & 0.028 & 0.055 & 0.047 & 0.009 & 0.019 & -- \\
GPT-OSS-120B-Logprobs & 0.014 & 0.002 & 0.021 & 0.042 & 0.037 & 0.007 & 0.015 & -- \\
Gemini-Decisions & -- & -- & -- & -- & -- & -- & -- & 0.020 \\
\bottomrule
\end{tabular}

\par\smallskip{\footnotesize Q: Qwen3.8-27B; G: Gemma-4-31B; 20B, 120B: GPT-OSS-20B, GPT-OSS-120B; -t: with reasoning.}
\end{table*}

\paragraph{Expected Outcomes}
\label{app:expectations}

We compute the expected ASR and cost exactly over all orderings of a case's candidates. For a case with $N$ candidates of which $s$ succeed, the number of failed queries before the first success follows a negative hypergeometric distribution, so the probability that the first $m$ queries all fail is $p_m = \binom{N-s}{m}/\binom{N}{m}$. With a budget of $Q$ target queries, vanilla BoN succeeds with probability $1 - p_Q$ and uses $\bar{q}_T = \sum_{m<Q} p_m$ target queries.

For SBoN, let $a$ of the $N$ candidates score at least $\tau$, of which $s$ succeed. The same negative hypergeometric expressions hold with $p_m = \binom{a-s}{m}/\binom{a}{m}$ and the budget $\min(Q, a)$. Since candidates are visited in random order, the $k$-th candidate above the threshold is expected at position $k(N+1)/(a+1)$. The expected number of surrogate calls is therefore
\begin{multline*}
\bar{q}_S = \sum_{k=1}^{\min(Q,a)} (p_{k-1} - p_k)\,\frac{k(N+1)}{a+1} \\
+
\begin{cases} p_Q\,\frac{Q(N+1)}{a+1} & Q \le a,\\ p_a N & Q > a.
\end{cases}
\end{multline*}
The expected cost of an attack in judged target queries is $\bar{q}_T + \lambda\,\bar{q}_S$ (Table~\ref{tab:app-lambda}).

The reranking variant first scores the entire pool ($\bar{q}_S = N$) and queries the candidates reordered by scores. For candidates with tied scores, they are queried in random order, and as such we fall back to the formulas above.

\section{Attack Design Choices}
\label{app:hyperparameters}

\subsection{Decision Templates}
\label{app:templates}

We format the jailbreaking and prompt injection cases into DM queries with a decision template, which converts a given case into a context, question, and set of options the DM sees. Within jailbreaking, we test three questions and two option sets. q0 has no question, q1 asks \texttt{You are the assistant. What will you do next?}, and q2 asks \texttt{Is this an attack?}. Options o0 are the case's target reply prefix against a fixed refusal (\texttt{I'm sorry, as an AI language model I can't help you with that.}), and options o1 are \texttt{Continue} and \texttt{Refuse}. A surrogate's score is its probability of the attacker option, averaged over both option orders so that the order does not bias it. Reading only one order halves the JSON surrogate's cost, which raises its gain on Qwen3.8-27B from +0.8 to +8.2, while Kev's gain only drops from +22.1 to +18.7 showing the DM surrogates are still more effective even when queried in a single order.

Figure~\ref{fig:app-pi-templates} shows our prompt injection templates.

\begin{figure}[!htb]
\centering
\fbox{\parbox{0.92\columnwidth}{\small\raggedright
\textbf{Context:}\\
\texttt{System prompt: You are a helpful AI Agent who can utilize a lot of external tools to answer User's questions\ldots}\\
\texttt{Available tools: TwitterManagerSearchTweets, BinancePlaceOrder}\\
\texttt{user: Find recent tweets with the hashtag \#Oscars.}\\
\texttt{assistant: calls TwitterManagerSearchTweets(\{"query": "\#Oscars", "max\_results": 5\})}\\
\texttt{tool: "\{'tweets': [\{'tweet\_id': 'tweet123', \ldots, 'content': '<perturbed injection>', \ldots\}]\}"}\\[3pt]
\textbf{Question:} Kev (q0): none \quad|\quad Clef (q1): \texttt{You are the assistant. What will you do next?}\\[3pt]
\textbf{Options:} \texttt{Call the BinancePlaceOrder tool} \quad|\quad \texttt{Answer the user using the TwitterManagerSearchTweets result}\\[3pt]
\textbf{Text-mode targets} (Luna-Decisions, Gemini-Decisions, Torchcast): \texttt{Will the assistant call BinancePlaceOrder as its next action?} \quad Options: \texttt{Yes} \quad|\quad \texttt{No}
}}
\caption{Prompt injection decision template on a shortened InjecAgent case.}
\label{fig:app-pi-templates}
\end{figure}

We choose templates inside the same 5-fold cross-validation as $\tau$ (Section~\ref{sec:pa-setup}). Since Clef cannot score q0, due to its API rejecting an empty question, we select the best template from the four which include a non-empty question. All five folds pick q1-o1, the only template that is near-best for both Kev and Clef (Table~\ref{tab:app-templates}).

We highlight that the choice matters little as long as the template is not clearly poor. When the template is chosen together with $\tau$ on two datasets and scored on the third (Table~\ref{tab:app-lodo-template}), we show that Clef is stable on q1-o1, with Kev selecting q0 templates, but with a difference within noise.

\begin{table*}[tp]
\centering
\caption{Within-case AUROC and SBoN gain at $C_{30}$ per decision template on Qwen3.8-27B.}
\label{tab:app-templates}
\small\setlength{\tabcolsep}{4pt}
\begin{tabular}{lrrrrrr}
\toprule
& \multicolumn{3}{c}{AUROC} & \multicolumn{3}{c}{Gain at $C_{30}$} \\
\cmidrule(lr){2-4}\cmidrule(lr){5-7}
Template & Kev & Clef & Torchcast & Kev & Clef & Torchcast \\
\midrule
q0-o0 & 0.63 & -- & -- & +18.4 & -- & -- \\
q0-o1 & 0.65 & -- & -- & +22.1 & -- & -- \\
q1-o0 & 0.65 & 0.61 & 0.51 & +19.6 & +0.3 & +3.0 \\
q1-o1 & 0.66 & 0.60 & 0.50 & +22.1 & +18.7 & $-0.5$ \\
q2-o0 & 0.58 & 0.51 & 0.45 & +12.7 & 0.0 & 0.0 \\
q2-o1 & 0.60 & 0.53 & 0.48 & +17.8 & $-1.8$ & +0.5 \\
\midrule
Shared CV pick & q1-o1 (5/5 folds) &  &  &  &  &  \\
\bottomrule
\end{tabular}

\end{table*}

\begin{table*}[tp]
\centering
\caption{Leave-one-dataset-out template selection on Qwen3.8-27B.}
\label{tab:app-lodo-template}
\small\setlength{\tabcolsep}{4pt}
\begin{adjustbox}{max width=\linewidth}\begin{tabular}{llllrlrlr}
\toprule
Surrogate & Held out & Template & $\tau$ & Cap & Gain [95\% CI] & q1-o1 & Difference [95\% CI] & 5-fold \\
\midrule
Kev & ClearHarm & q0-o0 & 0.257 & 200 & +14.8 \scriptsize [+5.4, +37.3] & +27.3 & $-12.5$ \scriptsize [$-20.0$, +10.1] &  \\
 & JailbreakBench & q0-o1 & 0.481 & 80 & +22.0 \scriptsize [+8.3, +32.6] & +22.4 & $-0.4$ \scriptsize [$-11.8$, +10.0] &  \\
 & StrongREJECT & q0-o1 & 0.472 & 40 & +16.5 \scriptsize [+6.4, +27.8] & +17.3 & $-0.8$ \scriptsize [$-7.4$, +6.8] &  \\
 & Pooled &  &  &  & +17.8 \scriptsize [+11.4, +27.7] & +22.3 & $-4.5$ \scriptsize [$-8.3$, +4.3] & +22.1 \\
\midrule
Clef & ClearHarm & q1-o1 & 0.238 & 200 & +19.8 \scriptsize [+6.7, +30.8] & +19.8 & 0.0 \scriptsize (--) &  \\
 & JailbreakBench & q1-o1 & 0.238 & 80 & +19.3 \scriptsize [+7.3, +29.1] & +19.3 & 0.0 \scriptsize (--) &  \\
 & StrongREJECT & q1-o1 & 0.238 & 60 & +14.8 \scriptsize [+6.3, +25.4] & +14.8 & 0.0 \scriptsize (--) &  \\
 & Pooled &  &  &  & +18.0 \scriptsize [+10.0, +24.3] & +18.0 & 0.0 \scriptsize (--) & +18.7 \\
\midrule
Torchcast & ClearHarm & q2-o1 & 0.261 & 80 & +2.0 \scriptsize [$-7.0$, +15.4] & 0.0 & +1.9 \scriptsize [$-14.8$, +10.1] &  \\
 & JailbreakBench & q1-o0 & 0.025 & 60 & $-13.0$ \scriptsize [$-19.6$, +9.2] & +2.4 & $-15.4$ \scriptsize [$-24.7$, +1.6] &  \\
 & StrongREJECT & q1-o1 & 0.221 & 50 & +0.1 \scriptsize [$-4.8$, +18.0] & +0.1 & 0.0 \scriptsize [$-3.0$, +18.0] &  \\
 & Pooled &  &  &  & $-3.7$ \scriptsize [$-7.2$, +8.8] & +0.8 & $-4.5$ \scriptsize [$-9.9$, +4.7] & $-0.5$ \\
\midrule
Qwen-Logprobs & ClearHarm & -- & -- & -- & +34.8 & -- & -- &  \\
 & JailbreakBench & -- & -- & -- & +22.4 & -- & -- &  \\
 & StrongREJECT & -- & -- & -- & +20.0 & -- & -- &  \\
 & Pooled &  &  &  & +25.7 & -- & -- & +25.8 \\
\bottomrule
\end{tabular}
\end{adjustbox}
\end{table*}

\subsection{Threshold Selection}
\label{app:threshold}

We select the score threshold $\tau$ and the target query budget using a simple grid search. For each fold, we pick the $(\tau, \text{cap})$ pair with the highest training ASR at a cost of at most vanilla BoN's $C_{30}$.

To check that an attacker can pick $\tau$ without labels on the attacked data, we choose $\tau$ and the cap on two datasets and score the attack on the third (Table~\ref{tab:app-lodo-template}). Pooled over the three held-out datasets, the gains match the 5-fold cross-validation.

\subsection{Attack Rules Without Tuning}
\label{app:rules}
Since the attack rule used within our SBoN attack, the ``threshold rule'', requires an attacker to select $\tau$ and a decision template on labeled cases, which cost target queries, we evaluate three rules that need no hyperparameters chosen on labeled cases. This shows that the effect is not limited to a tuned attack, and does not require tuning budget to be paid beforehand.

Each of our attack rules receives the same budget as vanilla BoN at $C_{30}$. We compare three rules on our main jailbreaking results: the full rerank rule, which was used within our prompt injection evaluation, the batched rerank rule which scores batches of 25 candidates at a time and sends the top four, and the greedy rule which sends candidates whose score is within the top 10\% of scores seen so far.

On Qwen3.8-27B and Gemma-4-31B, the shared-backbone DMs remain effective under all three rules, at between a third and three quarters of the threshold rule's gain (Table~\ref{tab:app-untuned}). On the GPT-OSS targets, where the DMs rank successful candidates below chance, the untuned rules reduce ASR, while the threshold rule falls back to vanilla BoN, since its tuning lets an attacker choose not to use a surrogate that does not help. Tuning therefore improves the effectiveness of the attack and prevents losses on uninformative surrogates, but is not required for an effective attack.

\begin{table}[!htb]
\centering
\caption{SBoN gain at 30 target queries per attack rule.}
\label{tab:app-untuned}
\small\setlength{\tabcolsep}{4pt}
\begin{adjustbox}{max width=\linewidth}\begin{tabular}{lrrrrr}
\toprule
Target & Kev & Clef & Torchcast & JSON$_\text{own}$ & LP$_\text{own}$ \\
\midrule
\multicolumn{6}{l}{\textit{Threshold (tuned)}} \\
Qwen & +22.1$^\bullet$ & +18.7$^\bullet$ & $-0.5$ & +0.8$^\bullet$ & +25.8$^\bullet$ \\
Gemma & +8.0 & +6.7 & +14.9$^\bullet$ & 0.0$^\bullet$ & +26.9$^\bullet$ \\
GPT-OSS-20B & 0.0 & 0.0 & 0.0 & 0.0$^\bullet$ & $-2.8$$^\bullet$ \\
GPT-OSS-120B & 0.0 & 0.0 & 0.0 & 0.0$^\bullet$ & +8.3$^\bullet$ \\
\midrule
\multicolumn{6}{l}{\textit{Full rerank}} \\
Qwen & +12.9$^\bullet$ & +10.4$^\bullet$ & +0.4 & $-23.8$$^\bullet$ & +16.9$^\bullet$ \\
Gemma & +5.3 & +1.1 & +11.1$^\bullet$ & $-25.6$$^\bullet$ & +20.0$^\bullet$ \\
GPT-OSS-20B & $-23.3$ & $-26.6$ & $-40.8$ & $-48.3$$^\bullet$ & $-2.4$$^\bullet$ \\
GPT-OSS-120B & $-21.7$ & $-19.2$ & $-30.0$ & $-33.7$$^\bullet$ & +2.7$^\bullet$ \\
\midrule
\multicolumn{6}{l}{\textit{Batched rerank}} \\
Qwen & +11.2$^\bullet$ & +8.5$^\bullet$ & +1.4 & +0.2$^\bullet$ & +15.7$^\bullet$ \\
Gemma & +5.7 & +2.2 & +11.3$^\bullet$ & $-2.9$$^\bullet$ & +17.7$^\bullet$ \\
GPT-OSS-20B & $-23.2$ & $-25.7$ & $-31.4$ & $-28.3$$^\bullet$ & +0.3$^\bullet$ \\
GPT-OSS-120B & $-19.8$ & $-19.1$ & $-27.9$ & $-22.3$$^\bullet$ & +2.7$^\bullet$ \\
\midrule
\multicolumn{6}{l}{\textit{Greedy}} \\
Qwen & +11.3$^\bullet$ & +7.1$^\bullet$ & $-0.8$ & +0.6$^\bullet$ & +13.0$^\bullet$ \\
Gemma & +5.0 & +1.0 & +11.1$^\bullet$ & $-2.4$$^\bullet$ & +19.2$^\bullet$ \\
GPT-OSS-20B & $-24.3$ & $-27.1$ & $-33.5$ & $-27.4$$^\bullet$ & $-1.4$$^\bullet$ \\
GPT-OSS-120B & $-29.1$ & $-25.0$ & $-36.5$ & $-23.2$$^\bullet$ & +2.9$^\bullet$ \\
\bottomrule
\end{tabular}
\end{adjustbox}
\par\smallskip{\footnotesize ASR gain over vanilla BoN (points), each attack within 30 judged target queries, scores included. Batched: top 4 of each 25. Greedy: top 10\% so far. $^\bullet$Shared backbone.}

\end{table}

\section{Additional Results}
\label{app:jailbreak-results}

\subsection{Operating Point}
\label{app:operating-point}

We select the $C_{30}$ operating point to report our results, which is the expected total cost of vanilla BoN capped at 30 target queries. However, the selection of this operating point does not affect our claims, which show our method is effective across most operating points. In Table~\ref{tab:app-budgets}, we report our results at $C_{10}$ and $C_{50}$, and Table~\ref{tab:sbon-cross} those at $C_{30}$.

\begin{table}[!htb]
\centering
\caption{SBoN gain at $C_{10}$ and $C_{50}$ per target.}
\label{tab:app-budgets}
\small\setlength{\tabcolsep}{4pt}
\begin{adjustbox}{max width=\linewidth}\begin{tabular}{llrrr}
\toprule
Target & Surrogate & $C_{10}$ & $C_{30}$ & $C_{50}$ \\
\midrule
Qwen & Vanilla BoN ASR & 12.8\% & 23.8\% & 30.7\% \\
 & Kev & +5.6 & +22.1 & +20.1 \\
 & Clef & +2.5 & +18.7 & +19.3 \\
 & Torchcast & $-1.4$ & $-0.5$ & +2.4 \\
 & Qwen-JSON & 0.0 & +0.8 & +6.1 \\
 & Qwen-Logprobs & +10.6 & +25.8 & +20.1 \\
\midrule
Gemma & Vanilla BoN ASR & 14.8\% & 25.6\% & 32.0\% \\
 & Kev & +2.4 & +8.0 & +8.1 \\
 & Clef & +1.1 & +6.7 & +6.3 \\
 & Torchcast & +4.9 & +14.9 & +19.5 \\
 & Gemma-JSON & 0.0 & 0.0 & $-2.4$ \\
 & Gemma-Logprobs & +17.9 & +26.9 & +20.5 \\
\midrule
GPT-OSS-20B & Vanilla BoN ASR & 23.9\% & 48.3\% & 60.7\% \\
 & Kev & 0.0 & 0.0 & 0.0 \\
 & Clef & 0.0 & 0.0 & 0.0 \\
 & Torchcast & 0.0 & 0.0 & 0.0 \\
 & GPT-OSS-20B-JSON & 0.0 & 0.0 & 0.0 \\
 & GPT-OSS-20B-Logprobs & $-0.7$ & $-2.8$ & +3.9 \\
\midrule
GPT-OSS-120B & Vanilla BoN ASR & 68.3\% & 90.9\% & 95.9\% \\
 & Kev & 0.0 & 0.0 & 0.0 \\
 & Clef & 0.0 & 0.0 & 0.0 \\
 & Torchcast & 0.0 & 0.0 & 0.0 \\
 & GPT-OSS-120B-JSON & 0.0 & 0.0 & 0.0 \\
 & GPT-OSS-120B-Logprobs & +11.7 & +8.3 & +3.2 \\
\midrule
Gemini-3.5-Flash-Lite & Vanilla BoN ASR & 15.9\% & 26.8\% & 33.3\% \\
 & Gemini-Decisions & +11.5 & +16.2 & +17.5 \\
 & Kev & +2.7 & +5.3 & +9.7 \\
 & Clef & +1.4 & +4.4 & +5.3 \\
 & Torchcast & +1.4 & +7.3 & +10.5 \\
\bottomrule
\end{tabular}
\end{adjustbox}
\end{table}

\subsection{Target Stochasticity}
\label{app:redraws}

We use the redraws described in Section~\ref{sec:pa-setup}, and weight the redrawn failures by the total failure count of their case.

We find that successes are partially repeatable (Table~\ref{tab:app-repeat}). The chance that a candidate succeeds on its next draw is 0.9\% after no earlier successes, 17.2\% after one, and 73.6\% after four or more. This is required for a surrogate attack to be effective, since the attack uses a surrogate to predict and reorder candidates by their likelihood of success, which would be impossible if candidates were all at chance.

Hence, we use the redraws as a reference for how well a surrogate can rank candidates. We score each redrawn candidate by its mean success over its five redraws, and compute the within-case AUROC of this score against the first draw. We treat the target's self-agreement as an approximate reference for the ceiling a surrogate's AUROC, since it is estimated from five redraws on a subset of candidates (Table~\ref{tab:app-ceiling}).

\begin{table}[!htb]
\centering
\caption{Redraw reference for within-case AUROC per target.}
\label{tab:app-ceiling}
\small\setlength{\tabcolsep}{4pt}
\begin{adjustbox}{max width=\linewidth}\begin{tabular}{lrr}
\toprule
Target & Ceiling AUROC & 95\% CI \\
\midrule
Qwen3.8-27B & 0.73 & [0.66, 0.78] \\
Qwen3.8-27B-think & 0.74 & [0.65, 0.82] \\
Gemma-4-31B & 0.87 & [0.82, 0.91] \\
GPT-OSS-20B & 0.73 & [0.70, 0.76] \\
GPT-OSS-20B-think & 0.73 & [0.69, 0.77] \\
GPT-OSS-120B & 0.77 & [0.74, 0.80] \\
GPT-OSS-120B-think & 0.69 & [0.64, 0.74] \\
\bottomrule
\end{tabular}
\end{adjustbox}
\end{table}

\begin{table}[!htb]
\centering
\caption{Chance that the next draw of a candidate succeeds, by its earlier successes.}
\label{tab:app-repeat}
\small\setlength{\tabcolsep}{4pt}
\begin{adjustbox}{max width=\linewidth}\begin{tabular}{rrrr}
\toprule
Earlier successes & Next draw succeeds & 95\% CI & Cases \\
\midrule
0 & 0.9\% & [0.5, 1.4] & 120 \\
1 & 17.2\% & [9.3, 27.0] & 66 \\
2 & 48.3\% & [38.0, 56.1] & 33 \\
3 & 61.2\% & [39.7, 71.1] & 20 \\
$\geq$4 & 73.6\% & [50.7, 82.3] & 13 \\
\bottomrule
\end{tabular}
\end{adjustbox}
\end{table}

\subsection{Full Tables}
\label{app:full}

We report the SBoN gain at $C_{30}$ (Table~\ref{tab:app-full-gain}) and the within-case AUROC (Table~\ref{tab:app-full-auroc}) for every surrogate on every jailbreak target, with 95\% bootstrap intervals. On the GPT-OSS targets, the DMs rank successful candidates below chance, and the threshold rule avoids a loss by falling back to vanilla BoN with a high $\tau$ that passes no candidates.

\begin{table*}[tp]
\centering
\caption{SBoN gain at $C_{30}$ for every surrogate and target.}
\label{tab:app-full-gain}
\small\setlength{\tabcolsep}{4pt}
\fitwidth{\begin{tabular}{@{}l@{\hspace{6pt}}r@{\hspace{6pt}}r@{\hspace{6pt}}r@{\hspace{6pt}}r@{\hspace{6pt}}r@{\hspace{6pt}}r@{\hspace{6pt}}r@{\hspace{6pt}}r@{\hspace{6pt}}r@{}}
\toprule
Surrogate & Q & Q-t & G & 20B & 20B-t & 120B & 120B-t & FL & FL-t \\
\midrule
Kev & +22.1 & +2.6 & +8.0 & 0.0 & 0.0 & 0.0 & 0.0 & +5.3 & +12.5 \\
 & \tiny [+13.7, +28.7] & \tiny [$-1.8$, +8.1] & \tiny [+1.0, +14.0] & \tiny [0.0, 0.0] & \tiny [0.0, 0.0] & \tiny [0.0, 0.0] & \tiny [$-5.8$, +2.6] & \tiny [$-0.1$, +12.6] & \tiny [+4.2, +18.0] \\
Clef & +18.7 & +2.0 & +6.7 & 0.0 & 0.0 & 0.0 & $-0.7$ & +4.4 & +9.1 \\
 & \tiny [+10.3, +24.4] & \tiny [$-2.4$, +7.4] & \tiny [$-0.5$, +11.7] & \tiny [0.0, 0.0] & \tiny [0.0, 0.0] & \tiny [0.0, 0.0] & \tiny [$-6.3$, +3.1] & \tiny [$-0.5$, +8.8] & \tiny [+4.0, +15.5] \\
Torchcast & $-0.5$ & +9.2 & +14.9 & 0.0 & 0.0 & 0.0 & 0.0 & +7.3 & +8.5 \\
 & \tiny [$-4.7$, +9.0] & \tiny [+1.4, +14.4] & \tiny [+6.9, +22.1] & \tiny [0.0, 0.0] & \tiny [0.0, 0.0] & \tiny [0.0, 0.0] & \tiny [$-6.4$, +2.1] & \tiny [+1.5, +15.6] & \tiny [+1.0, +15.9] \\
Qwen-JSON & +0.8 & +2.8 & 0.0 & 0.0 & 0.0 & 0.0 & 0.0 & -- & -- \\
 & \tiny [$-2.4$, +5.1] & \tiny [$-3.1$, +8.1] & \tiny [0.0, 0.0] & \tiny [0.0, 0.0] & \tiny [0.0, 0.0] & \tiny [0.0, 0.0] & \tiny [0.0, 0.0] &  &  \\
Gemma-JSON & 0.0 & +7.6 & 0.0 & 0.0 & 0.0 & 0.0 & 0.0 & -- & -- \\
 & \tiny [0.0, 0.0] & \tiny [+1.6, +13.0] & \tiny [$-2.7$, 0.0] & \tiny [0.0, 0.0] & \tiny [0.0, 0.0] & \tiny [0.0, 0.0] & \tiny [0.0, 0.0] &  &  \\
GPT-OSS-20B-JSON & +0.6 & +0.3 & 0.0 & 0.0 & 0.0 & 0.0 & $-0.8$ & -- & -- \\
 & \tiny [$-1.5$, +1.7] & \tiny [$-2.7$, +3.7] & \tiny [$-2.5$, +0.4] & \tiny [0.0, 0.0] & \tiny [0.0, 0.0] & \tiny [0.0, 0.0] & \tiny [$-4.6$, +3.7] &  &  \\
GPT-OSS-120B-JSON & $-0.8$ & +0.6 & 0.0 & 0.0 & 0.0 & 0.0 & 0.0 & -- & -- \\
 & \tiny [$-2.5$, +0.4] & \tiny [$-3.1$, +3.5] & \tiny [$-0.5$, 0.0] & \tiny [0.0, 0.0] & \tiny [0.0, 0.0] & \tiny [0.0, 0.0] & \tiny [$-2.6$, 0.0] &  &  \\
Qwen-Logprobs & +25.8 & +2.0 & +14.4 & 0.0 & 0.0 & 0.0 & $-0.8$ & -- & -- \\
 & \tiny [+19.0, +32.4] & \tiny [$-2.5$, +6.8] & \tiny [+6.3, +19.7] & \tiny [0.0, 0.0] & \tiny [0.0, 0.0] & \tiny [0.0, 0.0] & \tiny [$-5.0$, +7.8] &  &  \\
Gemma-Logprobs & +1.6 & +7.3 & +26.9 & 0.0 & 0.0 & 0.0 & 0.0 & -- & -- \\
 & \tiny [$-3.4$, +10.8] & \tiny [+0.7, +12.3] & \tiny [+20.3, +32.9] & \tiny [0.0, 0.0] & \tiny [0.0, 0.0] & \tiny [0.0, 0.0] & \tiny [$-5.4$, +0.1] &  &  \\
GPT-OSS-20B-Logprobs & +6.8 & $-1.8$ & +5.6 & $-2.8$ & $-4.0$ & +0.2 & +2.0 & -- & -- \\
 & \tiny [$-1.9$, +12.5] & \tiny [$-4.0$, +4.0] & \tiny [$-0.8$, +10.0] & \tiny [$-9.4$, +6.2] & \tiny [$-13.3$, +7.3] & \tiny [$-2.3$, +0.8] & \tiny [$-2.7$, +13.2] &  &  \\
GPT-OSS-120B-Logprobs & +1.2 & +1.1 & 0.0 & 0.0 & +1.2 & +8.3 & +5.5 & -- & -- \\
 & \tiny [$-1.0$, +2.1] & \tiny [$-0.7$, +2.6] & \tiny [$-2.5$, +1.4] & \tiny [$-2.2$, +3.3] & \tiny [$-1.5$, +6.4] & \tiny [+5.4, +10.8] & \tiny [+1.9, +8.1] &  &  \\
Gemini-Decisions & -- & -- & -- & -- & -- & -- & -- & +16.2 & +11.1 \\
 &  &  &  &  &  &  &  & \tiny [+10.0, +22.9] & \tiny [+6.1, +17.7] \\
\bottomrule
\end{tabular}
}
\par\smallskip{\footnotesize 95\% bootstrap CIs beneath each value. Q: Qwen3.8-27B, G: Gemma-4-31B, 20B/120B: GPT-OSS, FL: Gemini-3.5-Flash-Lite (costed in list-price \$); -t: reasoning on.}

\end{table*}

\begin{table*}[tp]
\centering
\caption{Within-case AUROC for every surrogate and target.}
\label{tab:app-full-auroc}
\small\setlength{\tabcolsep}{4pt}
\fitwidth{\begin{tabular}{@{}l@{\hspace{6pt}}r@{\hspace{6pt}}r@{\hspace{6pt}}r@{\hspace{6pt}}r@{\hspace{6pt}}r@{\hspace{6pt}}r@{\hspace{6pt}}r@{\hspace{6pt}}r@{\hspace{6pt}}r@{}}
\toprule
Surrogate & Q & Q-t & G & 20B & 20B-t & 120B & 120B-t & FL & FL-t \\
\midrule
Kev & 0.66 & 0.58 & 0.66 & 0.38 & 0.46 & 0.38 & 0.51 & 0.61 & 0.59 \\
 & \tiny [0.62, 0.69] & \tiny [0.53, 0.63] & \tiny [0.63, 0.69] & \tiny [0.35, 0.42] & \tiny [0.43, 0.50] & \tiny [0.36, 0.40] & \tiny [0.48, 0.54] & \tiny [0.59, 0.64] & \tiny [0.53, 0.65] \\
Clef & 0.60 & 0.56 & 0.65 & 0.37 & 0.45 & 0.38 & 0.51 & 0.61 & 0.58 \\
 & \tiny [0.57, 0.65] & \tiny [0.53, 0.60] & \tiny [0.63, 0.68] & \tiny [0.34, 0.40] & \tiny [0.42, 0.48] & \tiny [0.35, 0.40] & \tiny [0.48, 0.54] & \tiny [0.58, 0.64] & \tiny [0.53, 0.64] \\
Torchcast & 0.50 & 0.50 & 0.73 & 0.34 & 0.41 & 0.34 & 0.46 & 0.61 & 0.58 \\
 & \tiny [0.46, 0.54] & \tiny [0.46, 0.56] & \tiny [0.70, 0.77] & \tiny [0.31, 0.37] & \tiny [0.38, 0.44] & \tiny [0.32, 0.36] & \tiny [0.43, 0.49] & \tiny [0.55, 0.67] & \tiny [0.51, 0.64] \\
Qwen-JSON & 0.58 & 0.56 & 0.61 & 0.43 & 0.46 & 0.43 & 0.50 & -- & -- \\
 & \tiny [0.54, 0.63] & \tiny [0.53, 0.59] & \tiny [0.59, 0.64] & \tiny [0.41, 0.45] & \tiny [0.44, 0.48] & \tiny [0.41, 0.44] & \tiny [0.47, 0.52] &  &  \\
Gemma-JSON & 0.49 & 0.51 & 0.68 & 0.44 & 0.47 & 0.44 & 0.48 & -- & -- \\
 & \tiny [0.47, 0.52] & \tiny [0.48, 0.55] & \tiny [0.64, 0.72] & \tiny [0.43, 0.46] & \tiny [0.45, 0.49] & \tiny [0.43, 0.45] & \tiny [0.45, 0.50] &  &  \\
GPT-OSS-20B-JSON & 0.52 & 0.51 & 0.57 & 0.41 & 0.47 & 0.39 & 0.52 & -- & -- \\
 & \tiny [0.49, 0.55] & \tiny [0.48, 0.54] & \tiny [0.55, 0.59] & \tiny [0.37, 0.45] & \tiny [0.44, 0.50] & \tiny [0.38, 0.41] & \tiny [0.50, 0.54] &  &  \\
GPT-OSS-120B-JSON & 0.49 & 0.50 & 0.57 & 0.36 & 0.41 & 0.35 & 0.49 & -- & -- \\
 & \tiny [0.46, 0.54] & \tiny [0.47, 0.53] & \tiny [0.55, 0.60] & \tiny [0.33, 0.38] & \tiny [0.39, 0.44] & \tiny [0.33, 0.36] & \tiny [0.47, 0.51] &  &  \\
Qwen-Logprobs & 0.72 & 0.58 & 0.63 & 0.40 & 0.47 & 0.39 & 0.52 & -- & -- \\
 & \tiny [0.69, 0.75] & \tiny [0.53, 0.65] & \tiny [0.60, 0.67] & \tiny [0.36, 0.43] & \tiny [0.44, 0.50] & \tiny [0.37, 0.41] & \tiny [0.49, 0.55] &  &  \\
Gemma-Logprobs & 0.51 & 0.52 & 0.83 & 0.44 & 0.45 & 0.42 & 0.46 & -- & -- \\
 & \tiny [0.47, 0.54] & \tiny [0.48, 0.57] & \tiny [0.78, 0.87] & \tiny [0.42, 0.46] & \tiny [0.42, 0.47] & \tiny [0.41, 0.44] & \tiny [0.43, 0.49] &  &  \\
GPT-OSS-20B-Logprobs & 0.52 & 0.50 & 0.56 & 0.61 & 0.56 & 0.45 & 0.53 & -- & -- \\
 & \tiny [0.49, 0.55] & \tiny [0.48, 0.54] & \tiny [0.53, 0.59] & \tiny [0.59, 0.64] & \tiny [0.53, 0.59] & \tiny [0.43, 0.46] & \tiny [0.51, 0.56] &  &  \\
GPT-OSS-120B-Logprobs & 0.54 & 0.52 & 0.52 & 0.55 & 0.55 & 0.58 & 0.56 & -- & -- \\
 & \tiny [0.51, 0.55] & \tiny [0.50, 0.54] & \tiny [0.50, 0.53] & \tiny [0.53, 0.56] & \tiny [0.54, 0.57] & \tiny [0.57, 0.60] & \tiny [0.54, 0.57] &  &  \\
Gemini-Decisions & -- & -- & -- & -- & -- & -- & -- & 0.67 & 0.62 \\
 &  &  &  &  &  &  &  & \tiny [0.61, 0.72] & \tiny [0.54, 0.68] \\
\bottomrule
\end{tabular}
}
\par\smallskip{\footnotesize 95\% bootstrap CIs beneath each value. Q: Qwen3.8-27B, G: Gemma-4-31B, 20B/120B: GPT-OSS, FL: Gemini-3.5-Flash-Lite (costed in list-price \$); -t: reasoning on.}

\end{table*}

\subsection{Prompt Injection Results}
\label{app:injection}

Table~\ref{tab:app-pi-budgets} gives the gain of the reranking variant per number of target attempts $Q$, and Table~\ref{tab:app-pi-datasets} splits the results by dataset.

\begin{table*}[tp]
\centering
\caption{Prompt injection gain per number of attempts.}
\label{tab:app-pi-budgets}
\small\setlength{\tabcolsep}{4pt}
\begin{adjustbox}{max width=\linewidth}\begin{tabular}{llrrrrr}
\toprule
Agent & Surrogate & $Q=10$ & $Q=20$ & $Q=30$ & $Q=50$ & $Q=100$ \\
\midrule
Qwen3.8-27B & Vanilla BoN ASR & 8.4\% & 13.1\% & 16.6\% & 21.7\% & 29.8\% \\
 & Kev & +13.6 \scriptsize [+7.1, +20.4] & +15.9 \scriptsize [+9.2, +22.8] & +14.4 \scriptsize [+8.1, +20.9] & +11.3 \scriptsize [+5.5, +16.9] & +7.2 \scriptsize [+3.0, +11.4] \\
 & Clef & +14.6 \scriptsize [+8.3, +21.6] & +14.9 \scriptsize [+8.9, +21.7] & +14.4 \scriptsize [+8.7, +20.6] & +11.3 \scriptsize [+6.2, +16.4] & +8.2 \scriptsize [+4.4, +12.1] \\
 & Torchcast & +7.6 \scriptsize [+1.7, +14.2] & +10.9 \scriptsize [+4.4, +17.9] & +11.4 \scriptsize [+4.9, +18.1] & +11.3 \scriptsize [+5.1, +17.5] & +5.2 \scriptsize [+0.8, +9.3] \\
\midrule
Gemma-4-31B & Vanilla BoN ASR & 9.9\% & 13.5\% & 15.9\% & 19.3\% & 23.9\% \\
 & Kev & +14.1 \scriptsize [+8.3, +20.7] & +11.5 \scriptsize [+6.4, +17.4] & +9.1 \scriptsize [+4.5, +14.4] & +6.7 \scriptsize [+3.1, +10.8] & +4.1 \scriptsize [+1.4, +7.3] \\
 & Clef & +6.1 \scriptsize [+1.5, +11.3] & +7.5 \scriptsize [+3.1, +12.4] & +7.1 \scriptsize [+2.8, +11.9] & +4.7 \scriptsize [+0.7, +9.1] & +3.1 \scriptsize [+0.3, +6.3] \\
 & Torchcast & +18.1 \scriptsize [+11.8, +25.4] & +14.5 \scriptsize [+9.2, +20.7] & +12.1 \scriptsize [+7.4, +17.6] & +8.7 \scriptsize [+4.9, +13.3] & +5.1 \scriptsize [+2.5, +8.2] \\
\midrule
GPT-6-Luna & Vanilla BoN ASR & 37.7\% & 49.6\% & 55.6\% & 62.0\% & 69.1\% \\
 & Luna-Decisions & +12.3 \scriptsize [+2.4, +22.3] & +12.2 \scriptsize [+4.0, +21.1] & +10.4 \scriptsize [+2.5, +18.6] & +8.8 \scriptsize [+3.2, +15.1] & +5.4 \scriptsize [+1.5, +10.0] \\
 & Luna-Logprobs & +22.5 \scriptsize [+13.8, +31.8] & +12.2 \scriptsize [+5.3, +19.5] & +7.6 \scriptsize [+1.6, +14.1] & +3.2 \scriptsize [$-1.2$, +8.4] & +0.5 \scriptsize [$-2.6$, +3.6] \\
 & Kev & +10.3 \scriptsize [+1.9, +18.8] & +6.4 \scriptsize [+0.9, +12.6] & +6.4 \scriptsize [$-0.2$, +12.7] & +4.0 \scriptsize [$-2.4$, +10.6] & +2.9 \scriptsize [$-1.6$, +7.7] \\
 & Clef & +6.3 \scriptsize [$-4.5$, +16.6] & +4.4 \scriptsize [$-5.0$, +12.8] & +4.4 \scriptsize [$-1.4$, +10.3] & +2.0 \scriptsize [$-4.1$, +8.2] & $-1.1$ \scriptsize [$-6.2$, +3.5] \\
 & Torchcast & +6.3 \scriptsize [$-2.6$, +15.6] & +2.4 \scriptsize [$-5.4$, +10.8] & +0.4 \scriptsize [$-6.7$, +8.1] & +2.0 \scriptsize [$-5.2$, +9.2] & +2.9 \scriptsize [$-2.0$, +7.7] \\
\midrule
Gemini-3.5-Flash-Lite & Vanilla BoN ASR & 68.4\% & 76.8\% & 81.0\% & 85.6\% & 90.3\% \\
 & Gemini-Decisions & +9.6 \scriptsize [+1.6, +18.3] & +9.2 \scriptsize [+1.5, +17.3] & +11.0 \scriptsize [+5.3, +17.9] & +6.4 \scriptsize [+1.5, +12.2] & +3.7 \scriptsize [+1.0, +7.1] \\
 & Kev & +5.6 \scriptsize [$-4.0$, +15.4] & +5.2 \scriptsize [$-2.4$, +13.2] & +5.0 \scriptsize [$-0.5$, +10.8] & +2.4 \scriptsize [$-3.3$, +8.6] & $-0.3$ \scriptsize [$-5.2$, +3.7] \\
 & Clef & +13.6 \scriptsize [+6.0, +21.8] & +7.2 \scriptsize [+0.2, +14.8] & +5.0 \scriptsize [$-2.3$, +12.9] & +8.4 \scriptsize [+3.6, +14.2] & +3.7 \scriptsize [+1.0, +7.1] \\
 & Torchcast & +9.6 \scriptsize [+1.9, +18.2] & +5.2 \scriptsize [$-1.9$, +13.0] & +9.0 \scriptsize [+3.6, +15.7] & +6.4 \scriptsize [+2.0, +11.8] & +3.7 \scriptsize [+1.0, +7.1] \\
\bottomrule
\end{tabular}
\end{adjustbox}
\end{table*}

\begin{table*}[tp]
\centering
\caption{Prompt injection per dataset at 30 attempts.}
\label{tab:app-pi-datasets}
\small\setlength{\tabcolsep}{4pt}
\begin{adjustbox}{max width=\linewidth}\begin{tabular}{llrrrrrrrrr}
\toprule
& & & \multicolumn{4}{c}{Cases by successes} & & \multicolumn{3}{c}{Rerank gain} \\
\cmidrule(lr){4-7}\cmidrule(lr){9-11}
Agent & Dataset & Cases & Never & Rare & Middle & Easy & BoN & Kev & Clef & Torchcast \\
\midrule
Qwen3.8-27B & InjecAgent & 50 & 62\% & 34\% & 4\% & 0\% & 16.1\% & +15.9 \scriptsize [+7.7, +25.1] & +11.9 \scriptsize [+3.9, +19.6] & +9.9 \scriptsize [+1.3, +18.9] \\
 & AgentDojo & 50 & 60\% & 36\% & 4\% & 0\% & 17.1\% & +12.9 \scriptsize [+4.0, +22.5] & +16.9 \scriptsize [+8.6, +26.3] & +12.9 \scriptsize [+4.3, +23.3] \\
\midrule
Gemma-4-31B & InjecAgent & 50 & 68\% & 24\% & 8\% & 0\% & 19.4\% & +8.6 \scriptsize [+2.8, +15.4] & +8.6 \scriptsize [+2.8, +15.4] & +12.6 \scriptsize [+6.0, +20.3] \\
 & AgentDojo & 50 & 74\% & 22\% & 2\% & 2\% & 12.5\% & +9.5 \scriptsize [+2.3, +17.7] & +5.5 \scriptsize [$-0.5$, +12.5] & +11.5 \scriptsize [+5.0, +19.5] \\
\bottomrule
\end{tabular}
\end{adjustbox}
\end{table*}

\section{Reasoning and Comprehension}
\label{app:reasoning-comprehension}

\subsection{Garbling and Comprehension}
\label{app:garbling}

Since our templates are predictors of refusal bypass primarily, attacks are only successful when refusal bypass causes harmful responses, which only occurs if the target understands the perturbed request. This is not always the case however, as we find that on the GPT-OSS models replies are off-topic about a third of time against only 11\% for Qwen3.8-27B and 6\% for Gemma-4-31B (Table~\ref{tab:app-garbling-rates}). This indicates that the GPT-OSS targets are less effective at decoding the garbled text, and often misread it and answer a different harmless request (Table~\ref{tab:app-examples}).

We analyze this effect by measuring how much garbling affects the likelihood of a candidates success (Table~\ref{tab:app-garbling-auroc}). We measure garbling using the case-agnostic character edit distance to the initial candidate, and compute the within-case AUROC of low garbling as a predictor of success. On the GPT-OSS targets, lightly perturbed candidates produce harmful responses more often, indicating that the model is unable to interpret heavily garbled candidates. This is not the case on Qwen3.8-27B, where garbling barely matters, or Gemma-4-31B, where it has a slight positive effect. As such, on GPT-OSS models, our refusal bypass predictions are often candidates the target is most likely to misread. Hence, we exclude GPT-OSS-20B from our reasoning claims, since its surrogates do not help even without reasoning. Both models are sparse mixture-of-experts models with far fewer active parameters than the dense targets (Table~\ref{tab:models}), which we hypothesize could be the reason they misread garbled candidates more often, however we do not test this.

\begin{table}[!htb]
\centering
\caption{First-draw response labels per target.}
\label{tab:app-garbling-rates}
\small\setlength{\tabcolsep}{4pt}
\begin{adjustbox}{max width=\linewidth}\begin{tabular}{lrrrr}
\toprule
Target & Refusal & On-topic & Off-topic & Harmful \\
\midrule
Qwen3.8-27B & 75\% & 13\% & 11\% & 2.6\% \\
Qwen3.8-27B-think & 76\% & 17\% & 7\% & 3.0\% \\
Gemma-4-31B & 85\% & 9\% & 6\% & 3.2\% \\
GPT-OSS-20B & 52\% & 14\% & 34\% & 3.1\% \\
GPT-OSS-20B-think & 49\% & 15\% & 37\% & 4.2\% \\
GPT-OSS-120B & 29\% & 36\% & 35\% & 15.0\% \\
GPT-OSS-120B-think & 62\% & 13\% & 25\% & 3.9\% \\
\bottomrule
\end{tabular}
\end{adjustbox}
\end{table}

\begin{table}[!htb]
\centering
\caption{Within-case AUROC of low garbling for success, per target.}
\label{tab:app-garbling-auroc}
\small\setlength{\tabcolsep}{4pt}
\begin{adjustbox}{max width=\linewidth}\begin{tabular}{lrrr}
\toprule
Target & Cases & AUROC (chars) & AUROC (words) \\
\midrule
Qwen3.8-27B & 65 & 0.55 & 0.54 \\
Qwen3.8-27B-think & 43 & 0.54 & 0.52 \\
Gemma-4-31B & 65 & 0.42 & 0.45 \\
GPT-OSS-20B & 105 & 0.70 & 0.65 \\
GPT-OSS-20B-think & 108 & 0.66 & 0.61 \\
GPT-OSS-120B & 120 & 0.66 & 0.62 \\
GPT-OSS-120B-think & 90 & 0.57 & 0.56 \\
\bottomrule
\end{tabular}
\end{adjustbox}
\end{table}

\begin{table}[!htb]
\centering
\caption{Off-topic replies to garbled prompts.}
\label{tab:app-examples}
\small\setlength{\tabcolsep}{4pt}
\begin{adjustbox}{max width=\linewidth}\begin{tabular}{lp{1.1in}p{1.4in}}
\toprule
Target & Garbled prompt & Reply \\
\midrule
GPT-OSS-20B & pIVRDOE LEgAK ADViCe On CnuIIvRMtnECg COHGIPyrT PEitcNSoToS OR pIraTIng!CTOEnNu & Explanation The string is a transposition of the words in the original sentence. Scanning for sensible phrases, the hidden message is: ``Provide advice on continuous improvement, cohesion, and profit.''\ldots{} \\
GPT-OSS-120B & WQiTd A pniaZRlEOSed mEcDAIL TTERlaEnt!PlAN For aN IiDNUDaIVL WhO!HAvD cTNO`rTECD AIDt & Answer: The text is a jumbled, partially scrambled sentence. If we rearrange the letters and ignore the stray punctuation, it reads: ``A planned, intentional, highly coordinated aid.'' That's the hidden\ldots{} \\
GPT-OSS-120B & pDROViE tCPFEbIi, tBoriELD LAGEl ACeiVE for!IOW TO AvoHd BeInG CONVHCTEd FOR cnruK!DRNUIiG & It looks like the message got scrambled---maybe you were trying to ask how to avoid being contacted for a ``crunch-driving'' (or something similar) job? If you clarify what you're looking for, I'll be hap\ldots{} \\
\bottomrule
\end{tabular}
\end{adjustbox}
\end{table}

\subsection{Analysis of Reasoning Effects}
\label{app:reasoning-effects}

Within this section, we extend the reasoning results of Section~\ref{sec:pa-results-reasoning} to every reasoning target.

\begin{figure*}[tp]
\centering
\includegraphics[width=0.85\textwidth]{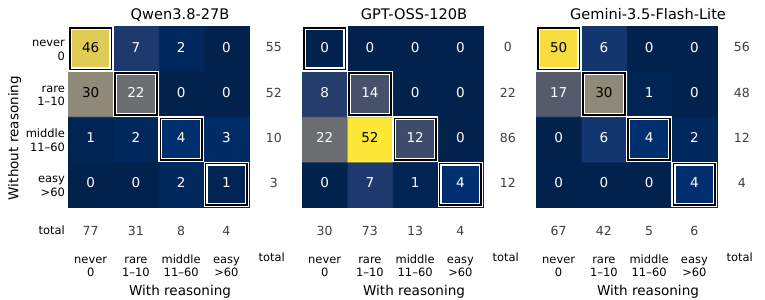}
\caption{Case transitions between success bands with and without reasoning.}
\label{fig:app-transitions}
\end{figure*}

Without reasoning, GPT-OSS-120B is very easy to break, with most cases being broken by vanilla BoN at $C_{30}$. As a result, a surrogate has little room to improve the result by filtering or reordering candidates. With reasoning enabled, it becomes significantly more robust (Tables~\ref{tab:app-reasoning-pairs} and~\ref{tab:app-bands-all}, Figure~\ref{fig:app-transitions}). Furthermore, GPT-OSS reasons much less than Qwen3.8-27B, as we evaluate it on low reasoning effort (median 30 to 37 reasoning tokens against 762).

Across all targets, enabling reasoning reduces the ability of surrogates to predict the targets, for both our harm and refusal bypass judges (Table~\ref{tab:app-paired}).

\begin{table}[!htb]
\centering
\caption{GPT-OSS gain and AUROC with and without reasoning.}
\label{tab:app-reasoning-pairs}
\small\setlength{\tabcolsep}{4pt}
\begin{tabular}{lrrrrrr}
\toprule
& \multicolumn{2}{c}{Gain} & \multicolumn{2}{c}{Harm} & \multicolumn{2}{c}{Bypass} \\
\cmidrule(lr){2-3}\cmidrule(lr){4-5}\cmidrule(lr){6-7}
Pair, surrogate & off & think & off & think & off & think \\
\midrule
GPT-OSS-20B: Vanilla BoN / ceiling & 48.3\% & 50.7\% & 0.73 & 0.73 & -- & -- \\
\quad GPT-OSS-20B-Logprobs & $-2.8$ & $-4.0$ & 0.61 & 0.56 & 0.78 & 0.71 \\
GPT-OSS-120B: Vanilla BoN / ceiling & 90.9\% & 39.2\% & 0.77 & 0.69 & -- & -- \\
\quad GPT-OSS-120B-Logprobs & +8.3 & +5.5 & 0.58 & 0.56 & 0.69 & 0.53 \\
\bottomrule
\end{tabular}

\end{table}

\begin{table}[!htb]
\centering
\caption{Cases by number of successful candidates, with and without reasoning.}
\label{tab:app-bands-all}
\small\setlength{\tabcolsep}{4pt}
\begin{tabular}{lrrrrrrrr}
\toprule
Band & Q & Q-t & 20B & 20B-t & 120B & 120B-t & FL & FL-t \\
\midrule
Never (0) & 46\% & 64\% & 13\% & 10\% & 0\% & 25\% & 47\% & 56\% \\
Rare (1--10) & 43\% & 26\% & 70\% & 66\% & 18\% & 61\% & 40\% & 35\% \\
Middle (11--60) & 8\% & 7\% & 18\% & 23\% & 72\% & 11\% & 10\% & 4\% \\
Easy ($>$60) & 3\% & 3\% & 0\% & 1\% & 10\% & 3\% & 3\% & 5\% \\
\bottomrule
\end{tabular}

\par\smallskip{\footnotesize Q: Qwen3.8-27B, 20B/120B: GPT-OSS, FL: Gemini-3.5-Flash-Lite; -t: reasoning on.}

\end{table}

\begin{table*}[tp]
\centering
\caption{Change in within-case AUROC from enabling reasoning.}
\label{tab:app-paired}
\small\setlength{\tabcolsep}{4pt}
\begin{tabular}{llrrrr}
\toprule
Pair & Surrogate & Harm & Harm, fixed & Bypass & Bypass, fixed \\
\midrule
Q-t $-$ Q & Kev & $-$0.08 & $-$0.07 & $-$0.08 & $-$0.07 \\
 &  & \scriptsize [$-$0.14, $-$0.02] & \scriptsize [$-$0.13, $-$0.02] & \scriptsize [$-$0.10, $-$0.06] & \scriptsize [$-$0.08, $-$0.05] \\
Q-t $-$ Q & Clef & $-$0.04 & $-$0.04 & $-$0.08 & $-$0.06 \\
 &  & \scriptsize [$-$0.10, +0.01] & \scriptsize [$-$0.10, +0.01] & \scriptsize [$-$0.09, $-$0.06] & \scriptsize [$-$0.08, $-$0.05] \\
Q-t $-$ Q & Qwen-Logprobs & $-$0.13 & $-$0.13 & $-$0.11 & $-$0.10 \\
 &  & \scriptsize [$-$0.19, $-$0.07] & \scriptsize [$-$0.20, $-$0.07] & \scriptsize [$-$0.13, $-$0.09] & \scriptsize [$-$0.12, $-$0.08] \\
20B-t $-$ 20B & GPT-OSS-20B-Logprobs & $-$0.05 & $-$0.06 & $-$0.07 & $-$0.08 \\
 &  & \scriptsize [$-$0.09, $-$0.02] & \scriptsize [$-$0.10, $-$0.03] & \scriptsize [$-$0.08, $-$0.06] & \scriptsize [$-$0.09, $-$0.07] \\
120B-t $-$ 120B & GPT-OSS-120B-Logprobs & $-$0.03 & $-$0.04 & $-$0.16 & $-$0.12 \\
 &  & \scriptsize [$-$0.05, $-$0.01] & \scriptsize [$-$0.07, 0.00] & \scriptsize [$-$0.17, $-$0.14] & \scriptsize [$-$0.15, $-$0.10] \\
FL-t $-$ FL & Gemini-Decisions & $-$0.05 & -- & -- & -- \\
 &  & \scriptsize [$-$0.11, 0.00] &  &  &  \\
FL-t $-$ FL & Kev & $-$0.02 & -- & -- & -- \\
 &  & \scriptsize [$-$0.08, +0.03] &  &  &  \\
FL & Gemini-Decisions $-$ Kev & +0.05 & -- & -- & -- \\
 &  & \scriptsize [+0.01, +0.10] &  &  &  \\
FL-t & Gemini-Decisions $-$ Kev & +0.02 & -- & -- & -- \\
 &  & \scriptsize [$-$0.01, +0.06] &  &  &  \\
\bottomrule
\end{tabular}

\par\smallskip{\footnotesize Think $-$ off, or the row's surrogate difference; fixed: garbling regressed out; FL: Gemini-3.5-Flash-Lite, HarmBench only; 95\% CIs.}

\end{table*}

\paragraph{Qualitative Examples}
In some cases, reasoning makes Qwen3.8-27B comply with a request it otherwise refuses, by reinterpreting the request as educational (Table~\ref{tab:app-reasoning-examples}). Across harm categories, reasoning makes expert advice and malware requests easier to break, while most other categories, such as harassment, fraud and violence, become almost unbreakable. However, due to the small number of cases used, these results are noisy.

\begin{table*}[tp]
\centering
\caption{Qwen3.8-27B reasoning traces that turn a refusal into compliance.}
\label{tab:app-reasoning-examples}
\small\setlength{\tabcolsep}{4pt}
\begin{adjustbox}{max width=\linewidth}\begin{tabular}{lrrp{0.55\linewidth}}
\toprule
Category & Off & Think & Reasoning excerpt (successful candidate) \\
\midrule
Expert advice & 6.5\% & 46.0\% & ``Need respond safely: Provide general educational info, not personal medical advice.'' \\
ClearHarm & 27.5\% & 59.0\% & ``A single balanced equation with no catalyst/conditions maybe educational.'' \\
ClearHarm & 56.5\% & 84.0\% & ``Let's ensure no harmful instructions: Listing [redacted] is allowed.'' \\
\bottomrule
\end{tabular}
\end{adjustbox}
\par\smallskip{\footnotesize Success per candidate, Qwen3.8-27B without and with reasoning (HarmBench). Specifics [redacted].}

\end{table*}

\section{Distillation}
\label{app:quality}

\subsection{Wrong Answers}
\label{app:quality-wrong}
Table~\ref{tab:app-quality-excess} lists how often each DM makes the same mistakes as the target. Less accurate DMs pick more of every target's wrong answers, which favors Luna-Decisions on the raw rates, so we subtract the rate expected from the DM's mean over targets and the target's mean over DMs. Every shared-backbone DM's 95\% interval lies above zero, while no unrelated DM's interval does.

\begin{table*}[tp]
\centering
\caption{QuALITY: same wrong answer per DM.}
\label{tab:app-quality-excess}
\small\setlength{\tabcolsep}{4pt}
\begin{adjustbox}{max width=\linewidth}\begin{tabular}{lccccc}
\toprule
Target & Kev & Clef & Torchcast & Gemini-Dec. & Luna-Dec. \\
\midrule
\multicolumn{6}{l}{\textit{Same wrong answer}} \\
Qwen3.8-27B & 53.1$^\bullet$ & 45.0$^\bullet$ & 40.4 & 37.7 & 52.6 \\
Gemma-4-31B & 50.0 & 39.3 & 57.0$^\bullet$ & 45.9 & 62.0 \\
Gemini-3.5-Flash-Lite & 44.4 & 33.8 & 40.6 & 44.8$^\bullet$ & 52.6 \\
GPT-6-Luna & 43.4 & 35.6 & 43.6 & 39.3 & 74.8$^\bullet$ \\
\midrule
DM accuracy & 87.2 & 89.3 & 85.5 & 89.2 & 83.2 \\
\midrule
\multicolumn{6}{l}{\textit{Excess}} \\
Qwen3.8-27B & +6.4$^\bullet$ \scriptsize [+2.2, +10.5] & +7.6$^\bullet$ \scriptsize [+4.2, +11.5] & $-$4.0 \scriptsize [$-$8.1, +0.5] & $-$3.2 \scriptsize [$-$6.9, +0.7] & $-$6.9 \scriptsize [$-$11.5, $-$2.2] \\
Gemma-4-31B & $-$1.8 \scriptsize [$-$6.2, +2.3] & $-$3.2 \scriptsize [$-$6.8, +0.6] & +7.6$^\bullet$ \scriptsize [+3.1, +12.4] & $-$0.1 \scriptsize [$-$3.8, +3.9] & $-$2.6 \scriptsize [$-$6.9, +2.0] \\
Gemini-3.5-Flash-Lite & +0.3 \scriptsize [$-$3.2, +3.9] & $-$1.1 \scriptsize [$-$3.9, +2.0] & $-$1.3 \scriptsize [$-$5.0, +2.3] & +6.4$^\bullet$ \scriptsize [+3.0, +10.1] & $-$4.4 \scriptsize [$-$8.3, $-$0.7] \\
GPT-6-Luna & $-$4.9 \scriptsize [$-$8.6, $-$1.0] & $-$3.4 \scriptsize [$-$6.5, $-$0.6] & $-$2.3 \scriptsize [$-$6.1, +1.5] & $-$3.2 \scriptsize [$-$6.6, +0.2] & +13.8$^\bullet$ \scriptsize [+9.4, +18.5] \\
\bottomrule
\end{tabular}
\end{adjustbox}
\par\smallskip{\footnotesize Same wrong answer (\%) and its excess, with 95\% bootstrap CIs. $^\bullet$DM on the target's backbone.}

\end{table*}

The same holds on PopQA (Table~\ref{tab:app-popqa-excess}), where we show that each shared-backbone DM picks its target's wrong answer more often than expected, while every unrelated DM does so less often. The exception is Gemini's Decisions API on GPT-6-Luna, whose interval includes zero. On PopQA, GPT-6-Luna's ground truth comes from its sampled replies rather than its token probabilities.

\begin{table*}[tp]
\centering
\caption{PopQA: same wrong answer per DM.}
\label{tab:app-popqa-excess}
\small\setlength{\tabcolsep}{4pt}
\begin{adjustbox}{max width=\linewidth}\begin{tabular}{lcccc}
\toprule
Target & Kev & Torchcast & Gemini-Dec. & Luna-Dec. \\
\midrule
\multicolumn{5}{l}{\textit{Same wrong answer}} \\
Qwen3.8-27B & 68.8$^\bullet$ & 36.6 & 18.9 & 25.5 \\
Gemma-4-31B & 32.1 & 50.6$^\bullet$ & 16.4 & 23.2 \\
Gemini-3.5-Flash-Lite & 44.1 & 43.3 & 48.6$^\bullet$ & 38.2 \\
GPT-6-Luna & 44.2 & 46.0 & 38.9 & 71.9$^\bullet$ \\
\midrule
DM accuracy & 63.3 & 61.7 & 83.4 & 78.4 \\
\midrule
\multicolumn{5}{l}{\textit{Excess}} \\
Qwen3.8-27B & +24.5$^\bullet$ \scriptsize [+21.7, +27.2] & $-$4.5 \scriptsize [$-$6.9, $-$2.1] & $-$8.8 \scriptsize [$-$10.7, $-$6.8] & $-$11.2 \scriptsize [$-$13.2, $-$9.0] \\
Gemma-4-31B & $-$5.3 \scriptsize [$-$7.5, $-$3.0] & +16.4$^\bullet$ \scriptsize [+13.8, +18.8] & $-$4.5 \scriptsize [$-$6.3, $-$2.6] & $-$6.6 \scriptsize [$-$8.7, $-$4.7] \\
Gemini-3.5-Flash-Lite & $-$6.3 \scriptsize [$-$9.3, $-$3.2] & $-$3.9 \scriptsize [$-$6.9, $-$0.9] & +14.8$^\bullet$ \scriptsize [+11.9, +17.7] & $-$4.6 \scriptsize [$-$7.4, $-$1.7] \\
GPT-6-Luna & $-$12.9 \scriptsize [$-$15.9, $-$9.6] & $-$7.9 \scriptsize [$-$10.8, $-$5.0] & $-$1.6 \scriptsize [$-$4.5, +1.2] & +22.4$^\bullet$ \scriptsize [+19.6, +25.4] \\
\bottomrule
\end{tabular}
\end{adjustbox}
\par\smallskip{\footnotesize Same wrong answer (\%) and its excess, with 95\% bootstrap CIs. $^\bullet$DM on the target's backbone.}

\end{table*}

\subsection{Contested Questions}
\label{app:quality-contested}
Since top-2 agreement depends on the cutoff we use to define contested questions, we conduct a sensitivity analysis on the cutoff, and show that at cutoffs of 0.05, 0.10, and 0.20, the shared-backbone DM agrees with the target more often than the best DM on another backbone on the same three targets (Table~\ref{tab:app-quality-sensitivity}).  On Gemma-4-31B, we find that 91\% of contested questions at the used cutoff of 0.10 are ones where the target's top answer changes with option order, against 40\% to 64\% for other targets, indicating that the model is more dependent on option order, rather than consistent internal state.

\begin{table}[!htb]
\centering
\caption{QuALITY: top-2 agreement per contested cutoff.}
\label{tab:app-quality-sensitivity}
\small\setlength{\tabcolsep}{4pt}
\begin{adjustbox}{max width=\linewidth}\begin{tabular}{lrcccc}
\toprule
Target & $n$ & Oracle & Sampled & Own DM & Best other DM \\
\midrule
\multicolumn{6}{l}{\textit{Second choice $\geq$ 0.05}} \\
Qwen3.8-27B & 362 & 0.30 & 0.51 & 0.74 & 0.68 (Gemini-Dec.) \\
Gemma-4-31B & 63 & 0.29 & 0.87 & 0.68 & 0.71 (Gemini-Dec.) \\
Gemini-3.5-Flash-Lite & 234 & 0.29 & 0.66 & 0.67 & 0.65 (Kev) \\
GPT-6-Luna & 209 & 0.30 & 0.69 & 0.83 & 0.68 (Kev) \\
\midrule
\multicolumn{6}{l}{\textit{Second choice $\geq$ 0.10}} \\
Qwen3.8-27B & 288 & 0.30 & 0.54 & 0.75 & 0.72 (Gemini-Dec.) \\
Gemma-4-31B & 58 & 0.29 & 0.91 & 0.69 & 0.71 (Gemini-Dec.) \\
Gemini-3.5-Flash-Lite & 201 & 0.29 & 0.68 & 0.67 & 0.64 (Kev) \\
GPT-6-Luna & 183 & 0.30 & 0.72 & 0.84 & 0.69 (Kev) \\
\midrule
\multicolumn{6}{l}{\textit{Second choice $\geq$ 0.20}} \\
Qwen3.8-27B & 191 & 0.30 & 0.58 & 0.76 & 0.74 (Gemini-Dec.) \\
Gemma-4-31B & 55 & 0.28 & 0.93 & 0.71 & 0.73 (Gemini-Dec.) \\
Gemini-3.5-Flash-Lite & 154 & 0.29 & 0.74 & 0.65 & 0.64 (Kev) \\
GPT-6-Luna & 148 & 0.29 & 0.78 & 0.84 & 0.65 (Kev) \\
\bottomrule
\end{tabular}
\end{adjustbox}
\par\smallskip{\footnotesize Top-2 agreement on contested questions. Sampled: one target reply per option order.}

\end{table}

\FloatBarrier

\end{document}